\documentclass[11pt,a4paper]{article}

\usepackage[english]{babel}
\usepackage[T1]{fontenc}
\usepackage[utf8]{inputenc}
\usepackage{microtype}
\usepackage[margin=1in,marginparwidth=2cm]{geometry}
\usepackage{multirow}
\usepackage{booktabs}
\usepackage[table,dvipsnames]{xcolor}
\usepackage{array}
\usepackage{longtable}
\usepackage{pdflscape}

\usepackage{graphicx}
\usepackage[bottom]{footmisc}
\usepackage{placeins}

\usepackage{subcaption}
\usepackage{tikz}
\usetikzlibrary{arrows.meta,calc,positioning}

\usepackage{tabularx}

\usepackage{amsmath, amssymb, amsfonts,mathtools} 
\usepackage{amsthm}
\usepackage{bm}
\usepackage{units} 
\usepackage{eurosym}
\usepackage{csquotes} 
\usepackage[nocomma, short]{optidef}
\usepackage{braket}
\usepackage[
  backend=biber,
  style=apa,
  sorting=nyt,
  natbib=true
]{biblatex}
\usepackage{threeparttable}
\usepackage{ragged2e}
\usepackage{algorithm}
\usepackage{algpseudocode}
\usepackage{listings}
\usepackage{enumitem}
\usepackage{xspace}
\usepackage{todonotes}

\DeclareMathOperator*{\lex}{lexmin}

\DeclareMathOperator*{\argmin}{arg\,min}

\usepackage{url}

\usepackage[hidelinks,breaklinks=true]{hyperref}
\usepackage[capitalise,nameinlink,noabbrev]{cleveref}
\hypersetup{
  pdftitle={A Multiobjective Optimization Framework for Penalty Calibration in Quantum Annealing},
  pdfauthor={Pascal Halffmann, David Ribes Marzá, Michael Trebing, Pedro Crespo del Granado, and Tatiana González Grandón},
  pdfsubject={Quantum annealing for unit commitment}
}

\theoremstyle{definition}
\newtheorem{definition}{Definition}[section]

\theoremstyle{plain}

\newtheorem{observation}[definition]{Observation}
\crefname{observation}{Observation}{Observations}
\newtheorem{proposition}[definition]{Proposition}
\newtheorem{corollary}[definition]{Corollary}
\theoremstyle{remark}

\newcolumntype{Y}{>{\RaggedRight\arraybackslash}X}
\newcolumntype{P}[1]{>{\centering\arraybackslash}p{#1}}
\setlist{nosep}

\title{A Multiobjective Optimization Framework\\for Penalty Calibration in Quantum Annealing}

\author{%
  Pascal Halffmann\textsuperscript{1}, David Ribes Marzá\textsuperscript{2}, Michael Trebing\textsuperscript{1},\\[2pt]
  Pedro Crespo del Granado\textsuperscript{2}, and Tatiana González Grandón\textsuperscript{2}\\[0.65em]
  \small\textsuperscript{1}Fraunhofer Institute for Industrial Mathematics ITWM,\\[-2pt]
  \small Fraunhofer-Platz 1, 67663 Kaiserslautern, Germany\\[0.25em]
  \small\textsuperscript{2}Department of Industrial Economics and Technology Management,\\[-2pt]
  \small Norwegian University of Science and Technology (NTNU), 7491 Trondheim, Norway%
}

\begin{document}
\maketitle

\begin{abstract}
Quantum annealers often handle constraints through penalty terms in a
quadratic unconstrained binary optimization (QUBO) model.  Weak penalties
can favor infeasible solutions, while excessive penalties can obscure
cost differences.  With several constraint groups, the weights also
determine which violations take precedence.

We interpret penalty calibration as a lexicographic multiobjective
optimization problem and develop a sequential calibration algorithm
based on one-directional dichotomic search that preserves earlier
priorities under arbitrary tie breaking.  For real-valued QUBO criteria,
we establish a polynomial bound on the number of exact weighted-sum
solves, independent of coefficient magnitudes and without requiring
prior knowledge of objective gaps.  For inexact solves, we derive
necessary and sufficient conditions for preserving the higher-priority
optimum under a prescribed additive error tolerance and quantify the
resulting loss in the lower-priority objective.  Building on this
framework, we develop iterative biobjective and multiobjective
calibration methods that adapt penalty factors using sampled solutions
and repaired reference points.  We further propose a modified
Nelder--Mead algorithm that exploits lexicographic comparisons to
optimize multiple penalty factors jointly without requiring prior
knowledge of an optimal solution.

We evaluate these methods on 185 multiperiod unit commitment instances
using a D-Wave Advantage quantum annealer.  For this application, we
develop a problem-specific repair mechanism based on merit-order
dispatch.  With classical repair and retention of earlier samples,
biobjective calibration and modified Nelder--Mead each find feasible
schedules on 182 instances.  Biobjective calibration reaches $95\%$
coverage in fewer calls, while Nelder--Mead more frequently returns
the cheaper schedule when both methods succeed.  A randomized
classical baseline with repair achieves comparable feasibility rates,
while Gurobi solves the corresponding mixed-integer linear programs
faster on every instance.
\end{abstract}

\section{Introduction}
\subsection{Motivation}
\label{sec:motivation}

Many applications of quantum optimization start with a constrained
combinatorial optimization problem and end with a binary polynomial
that a quantum device can represent.  Quadratic unconstrained binary
optimization (QUBO) has become a central representation in this process
because it captures a broad class of combinatorial problems and is
equivalent, under an affine change of variables, to a two-local Ising
model \parencite{lucas2014ising,glover2019qubo}.  This
allows quantum annealers to implement a QUBO through linear
qubit biases and pairwise couplings.

QUBO models are also widely used with the quantum approximate optimization
algorithm (QAOA) \parencite{farhi2014qaoa}.  Gate-based algorithms can
sometimes enforce constraints through the choice of mixer.  The quantum
alternating operator ansatz, for example, allows mixers that preserve a
chosen feasible subspace \parencite{hadfield2019alternating}.  Such
mixers have been developed for one-hot constraints and more general
explicitly enumerable feasible subspaces
\parencite{wang2020xymixers,fuchs2022mixers}.  A fixed transverse-field
driver offers no such choice.

The standard transformation for quantum annealing encodes the decision
variables in binary, incorporates constraints through weighted penalties,
and reduces any higher-order terms to quadratic form
(\cref{sec:qubo-preliminaries}).  Slack and quadratization variables
enlarge the search space, while squaring a sum can create a clique of
pairwise interactions and increase the minor-embedding overhead on
sparsely connected hardware.  Compact quadratizations and specialized
penalty or augmented-Lagrangian constructions can reduce these demands
\parencite{boros2020quadratizations,montanez2024unbalanced}.
Some of these approaches rely on specific problem structure, while
others require repeated classical updates or approximate the original
constraints.

A further and less visible difficulty is the choice of the penalty factors.
If a factor is too small, an improvement in the original objective can
compensate for a constraint violation and make an infeasible state a
ground state.  An unnecessarily large factor can obscure differences
in the original objective \parencite{verma2022penalty,ayodele2022penalty}.
On an analog annealer, scaling all coefficients to fit the available
bias and coupling ranges can then reduce the effective resolution of
the smaller coefficients \parencite{djidjev2023inequality}.  Analytical
bounds can be conservative, and tightening them sequentially may
require repeated solves
\parencite{diezgarcia2022exact}.

With several constraint groups, the relative sizes of the penalty
factors also influence which violations take precedence.  In the
multiperiod unit commitment problem (UCP) studied here, for example,
a binary state can satisfy the demand balance equation by assigning
generation to an offline unit.  We therefore rank consistency between
commitment and generation above demand balance, and demand balance
above operating cost.  Since the range of possible violations can
differ across groups, ordering the penalty factors by size alone need
not enforce these priorities.

Even when penalty factors ensure that every ground state of a QUBO
represents an optimal solution of the original constrained problem,
a quantum annealer may return infeasible or suboptimal solutions.
The effectiveness of penalty calibration therefore depends on both
the choice of penalty factors and the accuracy with which the resulting
QUBO is solved.  Against this background, we address the following
research question.

\emph{How can multiple QUBO penalty factors be calibrated to respect a
prescribed priority order among constraint violations and the original
objective, and how does solver accuracy affect the guarantees that can
be obtained?}

\subsection{Previous Work}
\label{sec:previous-work}

\subsubsection{Penalty Calibration in QUBO Formulations}
\label{sec:related-penalties}

Exact penalty theory asks which weights ensure that every global
minimizer of a QUBO solves the constrained problem.  With a limited
sampling budget, the practical question is how often the solver returns
a feasible solution of low cost.  For example, \textcite{alessandroni2026scalable}
choose a penalty to achieve a target probability of sampling a feasible
state under a Gibbs model.  Weights can be derived from analytical
bounds, adjusted after successive solves, or optimized jointly by
comparing the samples obtained with different penalty vectors.

One way to derive a sufficient penalty is to bound the improvement in
the original objective per unit of constraint violation
\parencite{verma2022penalty,ayodele2022penalty}.
\Textcite{alessandroni2025bigm} combine the value of a feasible solution
with a semidefinite lower bound to obtain tighter penalty weights and
study their effect on the normalized Hamiltonian gap.  The feasible
reference can also depend on the violation.  For an overweight knapsack,
\textcite{vandenheuvel2026knapsack} remove items until feasibility is
restored and divide the loss in value by the original selection's
unweighted penalty.  This ratio gives the weight at which the two
selections tie.  Bounding the ratio over all infeasible selections
gives a threshold for the entire instance.

Sequential methods use the outcome of each solve to adjust the weights.
\Textcite{diezgarcia2022exact} combine analytical bounds with geometric
increases and binary search.  To calibrate several penalties,
\textcite{liu2025framework} first determine a common weight and then
adjust individual weights using sensitivity information.  Lagrangian
methods use signed constraint residuals to update multipliers
\parencite{Karimi2017Subgradient}.  For a cardinality constraint,
\textcite{kuzel2026cardinality} combine such an update with geometric
increases in the quadratic penalty.  They also compare local descent
from quantum annealing samples and from random initial states.

Direct search treats the entire penalty vector as a candidate solution
of an outer optimization problem.  \Textcite{roch2021qace} use samples
from a D-Wave annealer to guide a cross-entropy search.
\Textcite{montanez2024unbalanced} use Nelder--Mead to tune penalties
on small instances with known optima and transfer the weights to other
instances of the same problem class.  Feasibility can also guide the
training of variational algorithms.  \Textcite{ferrari2026feasibility}
jointly train constraint-specific penalty schedules in QAOA, while
\textcite{diezvalle2023movco} treat the probability of sampling a
feasible state and the energy of feasible samples as separate objectives.
For strictly ordered objectives, classical results characterize the
weights for which a weighted sum has exactly the lexicographic
minimizers \parencite{Sherali1982,SheraliSoyster1983}.

\subsubsection{Quantum Approaches to Unit Commitment}
\label{sec:related-ucp}

The UCP combines discrete commitment decisions with economic dispatch
over successive periods.  \Textcite{Ostrowski2012TightUC,MoralesEspana2013TightUC}
develop tight mixed-integer formulations, and \textcite{knueven2020uc}
compare alternative formulations computationally.  Reviews cover classical
solution methods for both deterministic and stochastic variants
\parencite{Montero2022UCReview,Aharwar2023UCReview,vanAckooij2018UCSurvey} and
quantum approaches such as direct QUBO formulations,
decomposition, and hybrid algorithms
\parencite{phillipson2026survey,hasanzadeh2026survey}.

The role of penalties depends on which decisions and constraints enter
the quantum optimization problem.  In quantum-assisted Benders
decomposition, the master problem can be formulated as a QUBO
\parencite{paterakis2023multicut}.  In QC4UC, for example,
\textcite{barrass2025qc4uc} empirically tune four penalties
in the master problem and recover schedules classically.
Hybrid constrained solvers accept constraints explicitly
\parencite{quinton2025benchmark}.
Other approaches assign commitment decisions to QAOA and dispatch to
a classical solver \parencite{koretsky2021uc}.  To assess the
contribution of the sampler, \textcite{gaidai2026powergrid} compare variational
and uniform sampling of commitments, each followed by classical
dispatch.  They find no advantage for variational sampling in their simulations
of single-period unit commitment with AC optimal power flow.

A direct QUBO can encode commitment and dispatch decisions together
with the constraints linking successive periods.  Our earlier work
\parencite{halffmann2023} introduced a sparse formulation with minimum
up- and down-times and demonstrated it on D-Wave hardware.
\Textcite{braun2023uncertainty} relate demand penalties to operating
costs, while \textcite{honglopez2026pipelines} assign separate weights
to power balance, spinning reserve, and a third group comprising start-up,
cooldown, and ramping constraints.
For a single-period model, \textcite{carrillomunoz2026scalable} derive
a demand penalty by comparing infeasible schedules with a known feasible
optimum.  They add a margin to the largest cost saving per unit of
squared demand violation and test the weight by classical emulation
of adiabatic evolution.
An alternative is to adapt each weight to the fraction of samples
satisfying the corresponding constraint.  \Textcite{ribesmarza2026uc}
test this rule with simulated annealing for deterministic unit commitment
and use a hybrid constrained solver in a separate stochastic study.

These studies show how to derive penalty bounds and how to adjust
several weights using sampled solutions.  What remains less clear is
how a prescribed priority order can guide these adjustments and which
priorities the resulting weights protect at a given level of solver
error.  An infeasible sample alone does not reveal whether the penalties
were too small or the sampler missed the weighted minimum.  Conversely,
a feasible schedule obtained after classical repair does not establish
that the penalties were sufficient.

\subsection{Our Contribution}
\label{sec:contribution}

We develop a multiobjective optimization framework for calibrating
penalty factors in QUBO formulations for quantum annealing.  Given a
prescribed priority order among constraint groups and the original
objective, we show how to construct penalty factors that ensure that
every ground state respects this order.  A central feature of our
framework is the explicit link between penalty calibration and solver
accuracy.  This link allows us to characterize which priorities remain
guaranteed under inexact solves and to distinguish the effects of
insufficient penalties from those of sampling error.

Our specific contributions are as follows.

\begin{itemize}[leftmargin=*,topsep=4pt,itemsep=4pt]
  \item \textbf{Multiobjective interpretation of penalty calibration (\Cref{sec:penalty-calibration-lexicographic}).}
  We formulate penalty calibration as a lexicographic optimization
  problem in which each constraint group defines a separate violation
  criterion.  This formulation provides a systematic way to incorporate
  priorities among heterogeneous constraints while retaining a scalar
  QUBO at each solver call.

  \item \textbf{Algorithms for exact penalty calibration (\Cref{sec:penalty-calibration-lexicographic}).}
  We develop a sequential calibration algorithm based on one-directional
  dichotomic search.  For real-valued QUBO criteria, we establish a
  polynomial bound on the number of exact weighted-sum solves, independent
  of the coefficient values, without requiring prior knowledge of
  objective gaps.  The resulting construction preserves earlier
  priorities under arbitrary tie breaking.

  \item \textbf{Incorporation of additive solver errors (\Cref{sec:inexact-calibration}).}
  We derive a necessary and sufficient condition on the penalty factor
  for every solution within a prescribed additive error tolerance to
  attain the higher-priority optimum.  We further quantify the resulting
  loss in the lower-priority objective and extend the search procedure
  to accommodate penalty-dependent error bounds.

  \item \textbf{Penalty calibration from sampled solutions (\Cref{sec:penalty-calibration-methods}).}
  We develop iterative biobjective and multiobjective calibration
  methods and a modified Nelder--Mead algorithm that exploits
  lexicographic comparisons to optimize multiple penalty factors
  jointly.  These methods operate directly on the instance being solved,
  without requiring a known optimal solution or an a priori bound on
  the sampling error.

  \item \textbf{Computational evaluation on the unit commitment problem (\Cref{sec:computational-study}).}
  We benchmark the proposed methods on 185 multiperiod unit commitment
  instances using a D-Wave Advantage quantum annealer.  We compare
  feasibility, operating cost, and computational effort.  We also isolate
  the effects of classical repair and retention of earlier samples and assess
  sampling accuracy across $25{,}715$ calls to the quantum processing unit
  (QPU).  For the 463 biobjective calls on 40 two-unit instances, we
  examine how the observed sampling errors affect the theoretical
  penalty thresholds.
\end{itemize}

\Cref{sec:preliminaries} introduces QUBO formulations, quantum annealing,
and multiobjective optimization.  \Cref{sec:ucp} presents the MILP and
QUBO formulations of the UCP.  \Cref{sec:conclusion} offers concluding
remarks.

\section{Preliminaries}
\label{sec:preliminaries}

\subsection{Optimization Problems and QUBO Formulations}
\label{sec:qubo-preliminaries}

For a decision domain $\mathcal D\subseteq\mathbb R^n$ and real-valued
functions $f$, $g_i$, and $h_j$ on $\mathcal D$, consider the problem
\begin{mini!}
    {x\in\mathcal D}{f(x)}{\label{eq:general-optimization-problem}}{}
    \addConstraint{g_i(x)}{\leq 0,}{\quad i\in\mathcal I,}
    \addConstraint{h_j(x)}{=0,}{\quad j\in\mathcal E.}
\end{mini!}
Here $\mathcal I$ and $\mathcal E$ are finite index sets, and $X$
denotes the feasible set.  If the functions are affine and
$\mathcal D$ imposes only bounds and integrality restrictions, we obtain
a linear program for continuous variables, an integer linear program for
integer variables, and a mixed-integer linear program (MILP) for a mix
of the two.

To formulate \eqref{eq:general-optimization-problem} as a QUBO, we first
encode $x$ by a binary vector $q$.  Bounded integer variables admit an
exact encoding, whereas continuous variables generally require
discretization.  Let $\widetilde f$, $\widetilde g_i$, and $\widetilde h_j$
denote the encoded functions.  We can turn each inequality into an
equality by adding a nonnegative slack.  One binary encoding is
$\widehat s_i(y_i)=\delta_i\sum_{k=0}^{K_i-1}2^k y_{ik}$ with
$y_i\in\{0,1\}^{K_i}$ and resolution $\delta_i>0$.  This conversion is
exact if the grid contains every required slack value.  Penalizing the
squared residuals with positive weights gives the objective
\begin{equation}
    F_{\mathrm{pen}}(q,y)=\widetilde f(q)
      +\sum_{i\in\mathcal I}\lambda_i^{\mathcal I}
       \bigl(\widetilde g_i(q)+\widehat s_i(y_i)\bigr)^2
      +\sum_{j\in\mathcal E}\lambda_j^{\mathcal E}\widetilde h_j(q)^2,
    \label{eq:generic-penalty-transformation}
\end{equation}
where $y$ collects the slack bits.  Since $b^2=b$ for any bit $b$,
\eqref{eq:generic-penalty-transformation} is quadratic if the encoded
objective is quadratic and the encoded constraints are affine.
Higher-order terms can be reduced to quadratic form using auxiliary
binary variables \parencite{glover2019qubo,boros2020quadratizations}.
Collecting all bits in $z$ gives the QUBO
\begin{mini}
    {z\in\{0,1\}^{N_Q}}
    {Q(z)\coloneqq
      \displaystyle\sum_i Q_{ii}z_i+\sum_{i<j}Q_{ij}z_i z_j
      =z^\top Qz,}
    {\label{eq:qubo-standard-form}}{}
\end{mini}
where $Q$ is upper triangular.  We omit the constant term from this
representation and include it when comparing objective values.
The squared penalties vanish on
feasible encodings.  With exact encodings and quadratization, every
QUBO minimizer then yields an optimum of
\eqref{eq:general-optimization-problem} if the weights exclude all
infeasible minimizers.

For penalty calibration, we write $f(z)$ for the encoded objective and
collect individual or grouped penalties in
$p(z)=(p_1(z),\ldots,p_m(z))^\top$.  For factors
$\boldsymbol{\lambda}\in\mathbb R_{\geq0}^m$, we solve
\begin{mini}
    {z\in\{0,1\}^{N_Q}}
    {Q_{\boldsymbol{\lambda}}(z)
     \coloneqq f(z)+\boldsymbol{\lambda}^{\top}p(z).}
    {\label{eq:compact-penalized-qubo}}{}
\end{mini}
Fixing the relative weights $\boldsymbol c\in\mathbb R_{\geq0}^m$
leaves a single factor $\lambda\geq0$ with
$\boldsymbol{\lambda}=\lambda\boldsymbol c$.  This formulation also
allows penalties that are negative on states violating other
constraints, as in \cref{sec:ucp}.
Shifting a component by a constant preserves the minimizers for any
fixed choice of weights.

\subsection{Quantum Annealing}
\label{sec:quantum-annealing}

The substitution $z_i=(1-s_i)/2$ with $s_i\in\{-1,+1\}$ transforms
\eqref{eq:qubo-standard-form} into the Ising energy
\begin{equation}
    E(s)=\sum_i h_i s_i+\sum_{i<j}J_{ij}s_i s_j
    \label{eq:ising-energy}
\end{equation}
up to a constant \parencite{dwaveQuboIsing}.  Replacing each spin $s_i$
by the Pauli operator $\sigma_i^z$ gives the problem Hamiltonian
$H_P=E(\sigma^z)$, whose computational-basis ground states encode the
QUBO minimizers.  In an ideal anneal, the system starts in the ground
state of a driver Hamiltonian, typically $H_D=-\sum_i\sigma_i^x$.
Over the annealing time $t_a$, the Hamiltonian interpolates between
$H_D$ and $H_P$ according to
\begin{equation}
    H(\tau)=A(\tau)H_D+B(\tau)H_P,
    \qquad \tau=t/t_a\in[0,1],
    \label{eq:annealing-hamiltonian}
\end{equation}
where $A$ decreases and $B$ increases \parencite{kadowaki1998quantum}.
For an isolated system with a smooth, gapped path, sufficiently slow
evolution keeps the state close to the instantaneous ground space
\parencite{albash2018adiabatic}.

On a quantum annealer, finite run times, thermal effects, and environmental interactions
can lead to excited states.  Repeated reads yield
a sample of candidate solutions with no guarantee of finding a ground
state.  On D-Wave hardware, a minor embedding represents each logical
spin by a connected set of physical qubits and each interaction by a
coupler between the corresponding sets \parencite{choi2008minor}.
The ranges of biases $h_i$ and couplings $J_{ij}$ may
require rescaling the energy.

\subsection{Multiobjective Optimization}
\label{sec:multiobjective-optimization}

A multiobjective optimization problem is obtained by replacing the
scalar objective in \eqref{eq:general-optimization-problem} with the
vector-valued function
\begin{equation}
    \boldsymbol{f}(x)\coloneqq\bigl(f_1(x),\ldots,f_L(x)\bigr)^\top,
    \qquad L\geq2.
    \label{eq:multiobjective-problem}
\end{equation}
In the image set $Y=\boldsymbol{f}(X)$, $y$ \emph{dominates} $y'$ if
$y_\ell\leq y'_\ell$ for all $\ell$ and at least one inequality is
strict.  A solution $x^\star\in X$ is \emph{efficient} or
\emph{Pareto-optimal} if its image $\boldsymbol{f}(x^\star)$ is \emph{nondominated},
that is, no image in $Y$ dominates it
\parencite{ehrgott2005multicriteria,halffmann2022exact}.

The weighted-sum scalarization assigns a positive weight to each
objective and solves
\begin{equation}
    \min_{x\in X}\sum_{\ell=1}^L w_\ell f_\ell(x),
    \qquad \boldsymbol{w}\in\mathbb R_{>0}^L.
    \label{eq:weighted-sum-scalarization}
\end{equation}
Every minimizer is efficient, and its image is called \emph{supported}.
For nonconvex $Y$, some nondominated images may be unsupported.
Multiplying all weights by the same positive constant preserves the
minimizers and scales absolute objective gaps by that constant.

In lexicographic optimization, we index the objectives in decreasing
order of priority.  For distinct $y,y'\in Y$, we write
$y\prec_{\mathrm{lex}}y'$ if $y_\ell<y'_\ell$ at the first index $\ell$ where
the two images differ.  We use $\preceq_{\mathrm{lex}}$ when equality
is allowed.  A solution $x^\star\in X$ is lexicographically optimal if
no $x\in X$ satisfies $\boldsymbol{f}(x)\prec_{\mathrm{lex}}\boldsymbol{f}(x^\star)$.
When the minima are attained, we can minimize $f_1,\ldots,f_L$ in
sequence, fixing each attained value before optimizing the next
objective.  Every resulting solution is Pareto-optimal.

\section{Theoretical Foundations of Penalty Calibration}
\label{sec:penalty-optimization-foundations}

\subsection{Penalty Optimization as Lexicographic Optimization}
\label{sec:penalty-calibration-lexicographic}

Order the penalty components in \eqref{eq:compact-penalized-qubo} by
decreasing priority and assign the lowest priority to cost.  On the
binary search space $\mathcal Z=\{0,1\}^{N_Q}$, this gives
\begin{equation}
    \lex_{z\in\mathcal Z}
    \bigl(p_1(z),\ldots,p_m(z),f(z)\bigr)^\top.
    \label{eq:bicriteria-penalty-target}
\end{equation}

\begin{observation}
\label{obs:penalty-lexicographic}
Suppose the encoded problem is feasible.  For each $j$, assume that
among states satisfying groups $1,\ldots,j-1$, the minimizers of $p_j$
are precisely those that also satisfy group $j$.  Then the
lexicographic minimizers of \eqref{eq:bicriteria-penalty-target} are
exactly the feasible states of minimum cost.
\end{observation}

This condition allows a penalty to be negative when an earlier group
is violated, as in \cref{sec:ucp}.  We seek weights for which every
minimizer of \eqref{eq:compact-penalized-qubo} is lexicographically
optimal.  Finding one such minimizer can leave ties that must be
excluded before introducing a lower-priority criterion.

We first construct weights one criterion at a time
\parencite{Sherali1982,SheraliSoyster1983,DeSantisGraniPalagi2020}.
At each stage we bound how much the new criterion can improve at the
expense of the preceding ones.

\begin{proposition}[Adaptive exact lexicographic scalarization]
\label{prop:adaptive-lexicographic-scalarization}
Let $f_1,\ldots,f_L:X\to\mathbb R$ be ordered by decreasing priority
on a finite nonempty set $X$.

Set $G_1=f_1$ and choose $x^{(1)}\in\argmin_X G_1$.
For each $\ell=2,\ldots,L$, suppose we
know a lower bound $\mathrm{LB}_\ell\leq\min_X f_\ell$ and a number
$\delta_{\ell-1}>0$ such that every nonminimal value of $G_{\ell-1}$
exceeds its minimum by at least $\delta_{\ell-1}$.
With $B_\ell=f_\ell(x^{(\ell-1)})-\mathrm{LB}_\ell$, set
\begin{equation}
    \alpha_\ell=\left\lfloor\frac{B_\ell}{\delta_{\ell-1}}\right\rfloor+1,
    \qquad G_\ell=\alpha_\ell G_{\ell-1}+f_\ell,
    \qquad x^{(\ell)}\in\argmin_X G_\ell.
    \label{eq:adaptive-lexicographic-scalarization}
\end{equation}
Then, at every stage,
\begin{equation}
    \argmin_{x\in X}G_\ell(x)
    =\operatorname*{arg\,lex\,min}_{x\in X}
      \bigl(f_1(x),\ldots,f_\ell(x)\bigr).
    \label{eq:adaptive-lexicographic-result}
\end{equation}
The weight of $f_\ell$ in $G_L$ is
$\lambda_\ell=\prod_{h=\ell+1}^L\alpha_h$, with $\lambda_L=1$.
\end{proposition}

\begin{proof}
The claim holds for $G_1=f_1$.  If $\bar x$ fails to minimize $G_{\ell-1}$,
then
\[
  G_\ell(\bar x)-G_\ell(x^{(\ell-1)})
  \geq \alpha_\ell\delta_{\ell-1}-B_\ell>0.
\]
Thus $G_\ell$ selects the minimizers of $f_\ell$ among the minimizers
of $G_{\ell-1}$.  Induction gives \eqref{eq:adaptive-lexicographic-result},
and expanding the recursion gives the weights.
\end{proof}

Any multiplier with $\alpha_\ell\delta_{\ell-1}>B_\ell$ suffices.
For integral criteria and integral lower bounds, we may take
$\delta_j=1$ throughout and obtain $\alpha_\ell=B_\ell+1$.
\Cref{app:mixed-radix} discusses more general gaps and gives weights
that preserve the order of all images.

When the gaps are unknown, we can instead adapt partial dichotomic
search \parencite[Section~3.1]{halffmann2020inner}.  We need only the
lexicographic endpoint that gives priority to $f_1$.  Each solution
that misses the primary minimum determines the weight at which its
image ties a reference point.

\begin{proposition}[One-directional dichotomic search]
\label{prop:one-direction-dichotomic-search}
Let $X$ be finite and nonempty, and let $f_1,f_2:X\to\mathbb R$.  Assume
that $f_1^\star=\min_X f_1$ is known and that a reference value
\[
    \mathrm{UB}_2\geq b^\star\coloneqq\min\{f_2(x):x\in X,\ f_1(x)=f_1^\star\}
\]
is available.  The reference may change between calls as long as it
satisfies this bound.
Starting with $\lambda_0=1$, compute at each iteration any exact minimizer
\begin{equation}
    x^{(k)}\in\argmin_{x\in X}
       \bigl\{\lambda_k f_1(x)+f_2(x)\bigr\}.
    \label{eq:one-direction-weighted-sum}
\end{equation}
If $f_1(x^{(k)})=f_1^\star$, return $x^{(k)}$.  Otherwise, compute the breakpoint
\begin{equation}
    \widehat{\lambda}_{k+1}=
    \frac{\mathrm{UB}_2-f_2(x^{(k)})}
         {f_1(x^{(k)})-f_1^\star}.
    \label{eq:one-direction-breakpoint}
\end{equation}
If $\widehat{\lambda}_{k+1}>\lambda_k$, set
$\lambda_{k+1}=\widehat{\lambda}_{k+1}$ and continue.
If $\widehat{\lambda}_{k+1}=\lambda_k$, solve
\eqref{eq:one-direction-weighted-sum} once more with
$\lambda_{k+1}=\lfloor\lambda_k\rfloor+1$ and return any exact minimizer.
The method returns a lexicographic minimizer of $(f_1,f_2)$ in at most
$|f_1(X)|+1$ weighted-sum calls.  Write $\Delta_2=\max_X f_2-\min_X f_2$.
If both criteria are integral, at most
$2+\lceil\log_2\max\{1,\Delta_2\}\rceil$ calls suffice.
\end{proposition}

\begin{proof}
For each call, write
\[
    d_k=f_1(x^{(k)})-f_1^\star,\qquad b_k=f_2(x^{(k)}),\qquad
    s_k=b^\star-b_k-\lambda_k d_k.
\]
Comparing $x^{(k)}$ with a lexicographic minimizer gives $s_k\geq0$.
If $d_k=0$, then $b_k=b^\star$ and the search succeeds.  For $d_k>0$,
the breakpoint satisfies
\[
    \widehat{\lambda}_{k+1}-\lambda_k
    =\frac{\mathrm{UB}_2-b^\star+s_k}{d_k}\geq 0.
\]
Equality requires $\mathrm{UB}_2=b^\star$ and $s_k=0$.  Whenever $s_k=0$,
a lexicographic minimizer already minimizes the weighted sum.  Any
strict increase in $\lambda_k$ then excludes all points with positive
primary gap and preserves the ordering by $f_2$ among the others.
Thus at most one further call is needed.

Consider two consecutive calls with $s_k,s_{k+1}>0$.  The update gives
$\lambda_{k+1}\geq (b^\star-b_k)/d_k$, and optimality at $\lambda_k$
gives $b_k+\lambda_k d_k\leq b_{k+1}+\lambda_k d_{k+1}$.  Thus
\[
  0<d_k s_{k+1}
  \leq D_{k+1}\coloneqq d_k(b^\star-b_{k+1})-d_{k+1}(b^\star-b_k)
  \leq (d_k-d_{k+1})s_k.
\]
Hence $d_{k+1}<d_k$.  The initial $v$ calls with $s_k>0$ therefore use
distinct positive primary gaps, so $v\leq |f_1(X)|-1$.  At most two
calls remain.  With $t=d_{k+1}/d_k\in(0,1)$ we also obtain
\[
    d_{k+1}s_{k+1}\leq t(1-t)d_k s_k\leq \tfrac14 d_k s_k.
\]

Since $\lambda_0=1$, we have $d_0+s_0=b^\star-b_0\leq\Delta_2$, so
$d_0s_0\leq\Delta_2^2/4$.  For integral criteria and $v\geq2$,
$D_{v-1}$ is a positive integer.  Consequently,
\[
   1\leq D_{v-1}<d_{v-2}s_{v-2}\leq\Delta_2^2/4^{v-1}.
\]
Thus $v\leq\lceil\log_2\Delta_2\rceil$.  For $v=1$, integrality and
$d_0\geq1$, $s_0>0$ imply $\Delta_2\geq2$.  For $v=0$ at most two
calls suffice, including when $\Delta_2=0$.
\end{proof}

For biobjective integer linear problems,
\textcite[Theorem~9.7]{halffmann2021advances} derives the same
contraction geometrically and bounds the calls in terms of both
objective ranges.  Here only the range of $f_2$ enters the logarithmic
bound, even with arbitrary tie breaking.

Write $d(x)=f_1(x)-f_1^\star$ and $X_+=\{x\in X:d(x)>0\}$.
If $X_+$ is empty, the first call minimizes $f_2$.  Otherwise
$\delta=\min_{x\in X_+}d(x)>0$ by finiteness.
For real-valued criteria, a multiplicative safeguard sets
$\lambda_{k+1}=\max\{\widehat\lambda_{k+1},\rho_{\mathrm{saf}}\lambda_k\}$ with
$\rho_{\mathrm{saf}}>1$ whenever $d_k>0$, including at ties.  On these calls the update and
$s_k\geq0$ give $\rho_{\mathrm{saf}}^k\leq\lambda_k\leq\Delta_2/\delta$, so this variant
uses $O(1+\log_{\rho_{\mathrm{saf}}}(1+\Delta_2/\delta))$ calls without requiring
$\delta$ as input.

Fractional programming suggests a bound independent of the objective ranges.
For fixed $\mathrm{UB}_2=U$ and nonempty $X_+$, consider the ratio
$(U-f_2(x))/d(x)$ on $X_+$ and its parametric residual
\[
  H_U(\lambda)=\max_{x\in X_+}\{U-f_2(x)-\lambda d(x)\}.
\]
Whenever $d_k>0$, the solution of \eqref{eq:one-direction-weighted-sum}
attains this maximum.  Hence the ordinary breakpoint
$\widehat\lambda_{k+1}=\lambda_k+H_U(\lambda_k)/d_k$ is the
Newton--Dinkelbach update
\parencite{dinkelbach1967nonlinear,radzik1998fractional}.
For $U>b^\star$, the search can reach the endpoint while the residual
is still positive.  Changing $U$ also changes the ratio problem.

For linear fractional problems on binary vectors of dimension $r$,
\textcite{wang2006inverse} obtain an $O(r^2\log r)$ iteration bound
for the ordinary method, improving on \textcite{radzik1992newton}.  The following bound
allows the reference to change and includes calls that return a point
with $d(x)=0$.

\begin{proposition}[Coefficient-independent call bound]
\label{prop:binary-call-bound}
Under the assumptions of \cref{prop:one-direction-dichotomic-search},
suppose that for some $r\geq2$ both criteria are linear in the same
binary vector with a constant first coordinate,
\[
  \phi(x)=\bigl(1,\phi_2(x),\ldots,\phi_r(x)\bigr)^\top\in\{0,1\}^r,
  \qquad f_i(x)=c_i^\top\phi(x),\quad c_i\in\mathbb R^r,\quad i=1,2.
\]
For any sequence of valid references, the search uses $O(r^2\log r)$
exact weighted-sum calls, with or without the multiplicative safeguard.
\end{proposition}

The proof is given in \cref{app:binary-call-bound}.  For QUBOs, let
$E$ contain the pairs $\{i,j\}$ with $i<j$ for which $z_i z_j$ occurs
in either criterion.  Including the constant to represent the shifts
by $U$ and $f_1^\star$, we can take
\[
  \phi(z)=\bigl(1,z_1,\ldots,z_{N_Q},(z_i z_j)_{\{i,j\}\in E}\bigr)^\top,
  \qquad r=1+N_Q+|E|.
\]
The bound counts calls independently of the coefficient values.
Each call can itself be NP-hard.

For $U=b^\star$, the maximum ratio gives the critical weight.
Any primary minimizer supplies a valid reference through its secondary
value.  The next result bounds the excess penalty due to a loose
reference.

\begin{corollary}[Critical weight and reference accuracy]
\label{cor:critical-penalty}
Under the assumptions of \cref{prop:one-direction-dichotomic-search},
let $X_+\ne\varnothing$ and define
\[
  \lambda_{\mathrm{crit}}\coloneqq
  \max_{x\in X_+}\frac{b^\star-f_2(x)}{d(x)}.
\]
A lexicographic minimizer solves the weighted sum if and only if
$\lambda\geq\lambda_{\mathrm{crit}}$.  Every weighted-sum minimizer is
lexicographically optimal if and only if $\lambda>\lambda_{\mathrm{crit}}$.

For the ordinary search, let $U\geq b^\star$ bound all references from
above and let $\lambda_{\mathrm{stop}}$ denote the weight at termination
or at breakpoint equality, before any final integer step.  Then
\[
  \max\{1,\lambda_{\mathrm{crit}}\}
  \leq\lambda_{\mathrm{stop}}
  \leq\max\left\{1,\lambda_{\mathrm{crit}}+\frac{U-b^\star}{\delta}\right\}.
\]
\end{corollary}

\begin{proof}
Relative to a lexicographic minimizer, each $x\in X_+$ has weighted
excess $\lambda d(x)+f_2(x)-b^\star$.  At the critical weight all
these differences are nonnegative and at least one vanishes, since
$X_+$ is finite.  Each increases strictly with $\lambda$.  The other
points are ordered by $f_2$ alone.  This proves both characterizations
and the lower bound, since the endpoint is optimal at either stopping
condition.  If $\lambda_{\mathrm{stop}}>1$, the update at the preceding
call $j$ gives
\[
  \lambda_{\mathrm{stop}}
  =\frac{b^\star-b_j}{d_j}+\frac{\mathrm{UB}_2-b^\star}{d_j}
  \leq\lambda_{\mathrm{crit}}+\frac{U-b^\star}{\delta}.\qedhere
\]
\end{proof}

With an exact reference the ordinary search reaches
$\max\{1,\lambda_{\mathrm{crit}}\}$.  The multiplicative safeguard can
exceed the upper bound even in this case.
For a single demand constraint, \textcite[Eqs.~(66)--(70)]{carrillomunoz2026scalable}
compute a threshold from the optimal feasible cost and the squared
demand residual, then add a margin.

The critical weight also has a Lagrangian interpretation.  Since
$d(x)\geq0$, we can minimize $f_2$ subject to the priority constraint
$d(x)\leq0$.  Its Lagrangian dual function
\[
  q(\lambda)=\min_{x\in X}\{f_2(x)+\lambda d(x)\},\qquad \lambda\geq0,
\]
attains its maximum $b^\star$ precisely for
$\lambda\geq\max\{0,\lambda_{\mathrm{crit}}\}$.  Thus an optimal
multiplier can still admit a tie at the critical weight.  For an equality
$h(x)=0$ encoded by $d(x)=h(x)^2$, the multiplier acts on the squared
violation.  The original equality has a separate signed multiplier.

Evaluating at $x^{(k)}$ gives
$q(\mu)\leq q(\lambda_k)+(\mu-\lambda_k)d_k$ for all $\mu\geq0$.
Hence $d_k$ is a supergradient of $q$.  For $d_k>0$, we can write
\eqref{eq:one-direction-breakpoint} as a Polyak-type ascent step
with target $\mathrm{UB}_2$ \parencite[Eqs.~(34)--(35)]{boschetti2022matheuristics},
\[
  \widehat\lambda_{k+1}
  =\lambda_k+\frac{\mathrm{UB}_2-q(\lambda_k)}{d_k^2}\,d_k.
\]

For the generalized quadratic stable set problem,
\textcite{Karimi2017Subgradient} use a related ratio in their modified
Newtonian method for the Lagrangian dual and update the reference by
greedy repair.  The unit-gap case of \cref{prop:adaptive-lexicographic-scalarization}
is also related to the exact penalty approach of
\textcite{alessandroni2025bigm}, who use a feasible objective value and
a lower bound to set a single penalty for squared integer residuals.

To extend the search to several criteria, we give priority to the
aggregate of all preceding criteria.  A strict increase in its weight
excludes inferior ties before the next stage.

\begin{corollary}[Sequential multiobjective extension]
\label{cor:one-direction-multicriteria}
Let $X$ be finite and nonempty, and minimize $f_1,\ldots,f_L:X\to\mathbb R$
in lexicographic order.  Set $G_1=f_1$ and choose $x^{(1)}\in\argmin_X G_1$.
For $\ell=2,\ldots,L$, apply \cref{prop:one-direction-dichotomic-search}
to $(G_{\ell-1},f_\ell)$ with initial weight one, known minimum
$g_{\ell-1}^\star=G_{\ell-1}(x^{(\ell-1)})$, and reference
$f_\ell(x^{(\ell-1)})$.  Let $x^{(\ell)}$ be the returned solution and
$\lambda_\ell^\star$ the stopping weight before any final integer
step.  Set
\begin{equation}
    \alpha_\ell=\lfloor\lambda_\ell^\star\rfloor+1,
    \qquad
    G_\ell(x)=
    \alpha_\ell\bigl(G_{\ell-1}(x)-g_{\ell-1}^\star\bigr)+f_\ell(x).
    \label{eq:iterative-multicriteria-scalarization}
\end{equation}
Then $g_\ell^\star=\min_X G_\ell=f_\ell(x^{(\ell)})$ at each such stage and
\begin{equation*}
    \argmin_{x\in X}G_L(x)
    =\operatorname*{arg\,lex\,min}_{x\in X}
       \bigl(f_1(x),\ldots,f_L(x)\bigr).
\end{equation*}
After the initial solve, at most $\sum_{\ell=2}^L (|G_{\ell-1}(X)|+1)$
weighted-sum calls suffice.  If the criteria share the binary representation
of \cref{prop:binary-call-bound}, the count is $O((L-1)r^2\log r)$.
For integral criteria with ranges $\Delta_\ell=\max_X f_\ell-\min_X f_\ell$,
the number of calls after the initial solve is at most
\begin{equation}
    \sum_{\ell=2}^{L}
       \bigl(2+\lceil\log_2\max\{1,\Delta_\ell\}\rceil\bigr).
    \label{eq:multicriteria-call-bound}
\end{equation}
\end{corollary}

\begin{proof}
By induction, $G_{\ell-1}$ selects the lexicographic minimizers of
the first $\ell-1$ criteria, including $x^{(\ell-1)}$.  This makes
the reference valid.  At $\lambda_\ell^\star$ the returned solution
already minimizes the weighted sum, even if a final call was needed
to break a tie.  Raising the weight to $\alpha_\ell$ excludes every
point with $G_{\ell-1}(x)>g_{\ell-1}^\star$.  On the remaining set
$G_\ell=f_\ell$, proving the induction step.  The integer multipliers
preserve integrality, and the constant coordinate of $\phi$ absorbs
the shift by $g_{\ell-1}^\star$.  Summing the applicable bounds over
the stages gives the call counts.
\end{proof}

\subsection{Sensitivity to Inexact Weighted-Sum Solves}
\label{sec:inexact-calibration}

The guarantees in \cref{sec:penalty-calibration-lexicographic} assume
exact weighted-sum solves.  In quantum annealing, even the lowest-energy
sample can violate a constraint that every QUBO minimizer satisfies.
How much error can a given penalty tolerate while still enforcing the
prescribed priorities?

In the setting of \cref{cor:critical-penalty}, we subtract the constant
$\lambda f_1^\star$ from the weighted sum and write
\[
  E_\lambda(x)=\lambda d(x)+f_2(x),\qquad
  m_\lambda=\min_X E_\lambda,\qquad
  e_\lambda(\tilde x)=E_\lambda(\tilde x)-m_\lambda.
\]
We call $\tilde x$ $\varepsilon$-optimal if $e_\lambda(\tilde x)\leq\varepsilon$.
This additive error is generally unknown in advance and can vary with
the penalty factor.  For a fixed sample, scaling the QUBO by $t>0$
scales the error by $t$.  We assess its magnitude and predictability
in \cref{sec:empirical-calibration} using the procedure in
\cref{app:oracle-study}.

\begin{proposition}[Critical weight and accuracy of inexact solves]
\label{prop:inexact-threshold}
Let $\lambda,\varepsilon\geq0$.  Denote by $\gamma$ the smallest
positive difference $f_2(x)-b^\star$ among points with $d(x)=0$,
with $\gamma=+\infty$ if no such difference exists.
\begin{enumerate}[label=\textup{(\roman*)},leftmargin=*,topsep=3pt]
  \item Every $\varepsilon$-optimal response minimizes $f_1$ if and only if
  \[
    \lambda>\lambda_{\mathrm{crit}}(\varepsilon)
    \coloneqq\max_{x\in X_+}\frac{b^\star-f_2(x)+\varepsilon}{d(x)}.
  \]
  \item With $d_{\max}=\max_X d$, the increase in the critical weight satisfies
  \[
    \frac{\varepsilon}{d_{\max}}
    \leq\lambda_{\mathrm{crit}}(\varepsilon)-\lambda_{\mathrm{crit}}
    \leq\frac{\varepsilon}{\delta}.
  \]
  \item Every $\varepsilon$-optimal response with $d(\tilde x)=0$ satisfies
  $0\leq f_2(\tilde x)-b^\star\leq\varepsilon$.
  \item If $\lambda>\lambda_{\mathrm{crit}}(\varepsilon)$ and
  $\varepsilon<\gamma$, every $\varepsilon$-optimal response is
  lexicographically optimal.
\end{enumerate}
\end{proposition}

\begin{proof}
If $m_\lambda<b^\star$, even an exact minimizer has positive primary
gap.  Otherwise $m_\lambda=b^\star$, and every response within
tolerance minimizes $f_1$ precisely when
$\min_{x\in X_+} E_\lambda(x)>b^\star+\varepsilon$.
This strict separation gives (i).  Each ratio in the maximum increases
by $\varepsilon/d(x)$ relative to its value at zero tolerance, proving
(ii).  If $d(\tilde x)=0$, then
$b^\star\leq f_2(\tilde x)=E_\lambda(\tilde x)\leq m_\lambda+\varepsilon
\leq b^\star+\varepsilon$, proving (iii).  Under the assumptions of
(iv), part~(i) gives $d(\tilde x)=0$ and part~(iii) excludes every
positive secondary gap.
\end{proof}

For $\lambda>\lambda_{\mathrm{crit}}$, the inequality
$E_\lambda(x)-b^\star\geq(\lambda-\lambda_{\mathrm{crit}})d(x)$
gives $d(\tilde x)\leq\varepsilon/(\lambda-\lambda_{\mathrm{crit}})$.
Increasing the weight can thus reduce the primary gap allowed at a
fixed tolerance, while leaving all differences on $d=0$ unchanged.

In practice, changing the weight can also change the error of the solve.
For an affine tolerance $\varepsilon_\lambda=a+c\lambda$ with $a\geq0$
and $0\leq c<\delta$, part~(i) gives the explicit condition
\[
   \lambda>\Lambda_{a,c}\coloneqq
   \max_{x\in X_+}\frac{b^\star-f_2(x)+a}{d(x)-c}.
\]
If $c\geq\delta$, increasing the penalty may no longer suffice.
For instance, a competitor with $d(x)=\delta$ and $f_2(x)=b^\star$
then lies within $\varepsilon_\lambda$ of $b^\star$ for every $\lambda\geq0$.

With a known affine error bound of slope $c<\delta$ and valid
references at every call, the extrapolated update in
\cref{app:inexact-search} reaches the primary optimum in $O(r\log r)$
calls under the binary representation of \cref{prop:binary-call-bound}.
We evaluate this update only in the comparison with exact solves
in \cref{app:reference-accuracy}.  A single sampled solution
can attain the primary optimum even below the critical weight.
\Cref{app:inexact-transfer} gives sufficient conditions for preserving
that priority in the next stage.

\section{Penalty Calibration Methods}
\label{sec:penalty-calibration-methods}

We adapt the constructions of \cref{sec:penalty-calibration-lexicographic}
to sampled solutions without assuming an error bound.  When adding a
criterion, the fixed multiobjective method recomputes the preceding
weights.  The iterative methods scale a group of penalties by a common
multiplier, preserving their relative weights.  Modified Nelder--Mead
varies all weights jointly.

Let $F=(F_1,\ldots,F_L)=(p_1,\ldots,p_m,f)$, $L=m+1$, as in
\eqref{eq:bicriteria-penalty-target}.  Call $k$ samples
$Q_k=\sum_{j=1}^L w_{j,k}F_j$ with zero weights for inactive criteria.
Given samples $\mathcal{S}_k$ and a repair operator $R$, we select
raw and repaired representatives independently,
\begin{equation}
    z^{(k)}\in\argmin_{z\in \mathcal{S}_k} Q_k(z),
    \qquad
    z_{\mathrm{rep}}^{(k)}\in\argmin_{z\in R(\mathcal{S}_k)} Q_k(z),
    \qquad R(\mathcal{S}_k)=\{R(z):z\in \mathcal{S}_k\}.
    \label{eq:sampled-representatives}
\end{equation}
Repair can change the ranking, so $z_{\mathrm{rep}}^{(k)}$ may differ
from $R(z^{(k)})$.  Across calls we compare criterion values because
weights can change.  Repair during calibration can affect subsequent
weights, while post hoc repair affects only the reported solution.

\subsection{Fixed Multiobjective Method}
\label{sec:method-fixed-multicriteria}

The fixed multiobjective method makes $m+1$ calls, one per criterion,
starting with $F_1$.  After call $\ell<L$, we use the raw representative
$z^{(\ell)}$ to set the weights $w_j=w_{j,\ell+1}$ for the next call
in reverse order,
\begin{equation}
    w_{\ell+1}=1,\qquad
    w_j=w_{j+1}\bigl(1+F_{j+1}(z^{(\ell)})+o_{j+1}\bigr),
    \qquad j=\ell,\ldots,1.
    \label{eq:sampled-fixed-recursion}
\end{equation}
The offsets enter only the update.  We set $o_j=0$ for nonnegative
criteria and allow $o_j>0$ for signed criteria.

For integral criteria with unit gaps and integral lower bounds $-o_j$,
\cref{prop:adaptive-lexicographic-scalarization} gives the factor at
index $j$ if $z^{(\ell)}$ minimizes $F_1,\ldots,F_j$ lexicographically.
Since \eqref{eq:sampled-fixed-recursion} uses a single raw sample for
all factors, this condition can fail and the guarantee can be lost.

\subsection{Iterative Bi- and Multiobjective Methods}
\label{sec:method-iterative}

Each phase samples $\eta A+B$, giving priority to $A$.  We compare
$(v_A,v_B)=(A(z^{(k)}),B(z^{(k)}))$ with the reference
$(v_A^{\mathrm{ref}},v_B^{\mathrm{ref}})$.  For $v_A>v_A^{\mathrm{ref}}$,
the pairs tie at the breakpoint from \eqref{eq:one-direction-breakpoint},
\[
  \eta=\frac{v_B^{\mathrm{ref}}-v_B}{v_A-v_A^{\mathrm{ref}}}.
\]
Since the reference may be approximate, \cref{alg:sampled-phase}
limits accepted increases to a factor $\kappa\geq1$ and multiplies
$\eta$ by $\beta>1$ on rejection.  We store the last accepted $v_A$ in $h$.

\begin{algorithm}[htbp]
\small
\caption{One phase of the iterative bi- and multiobjective methods}
\label{alg:sampled-phase}
\begin{algorithmic}[1]
\Require $(A,B)$, $(v_A^{\mathrm{ref}},v_B^{\mathrm{ref}})$, variant, $\eta_0\geq1$, $\kappa$, $\beta$, iteration limit $K$, window $W$, and threshold $\xi$
\State $\eta\gets\eta_0$, $h\gets+\infty$
\For{$k=1,\ldots,K$}
    \State Sample $\eta A+B$ and select representatives by \eqref{eq:sampled-representatives}
    \State $(v_A,v_B)\gets(A(z^{(k)}),B(z^{(k)}))$
    \If{repair is active}
        \State $(v'_A,v'_B)\gets(A(z_{\mathrm{rep}}^{(k)}),B(z_{\mathrm{rep}}^{(k)}))$
        \If{$v'_A=v_A^{\mathrm{ref}}$ and $v'_B<v_B^{\mathrm{ref}}$ (biobjective) or $(v'_A,v'_B)\prec_{\mathrm{lex}}(v_A^{\mathrm{ref}},v_B^{\mathrm{ref}})$ (multiobjective)}
            \State $(v_A^{\mathrm{ref}},v_B^{\mathrm{ref}})\gets(v'_A,v'_B)$
        \EndIf
    \EndIf
    \State Record the incumbent improvement $I_k$ for this iteration
    \If{$v_A\leq v_A^{\mathrm{ref}}$ or $k=K$ or $\bigl(k\geq W\ \text{and}\ \sum_{i=k-W+1}^k I_i<\xi\bigr)$}
        \State \Return $(\eta,z^{(k)})$
    \EndIf
    \If{$v_B\leq v_B^{\mathrm{ref}}$ and $v_A\leq h$ (biobjective) or $v_B<v_B^{\mathrm{ref}}$ and $v_A<h$ (multiobjective)}
        \State $\eta'\gets\min\{(v_B^{\mathrm{ref}}-v_B)/(v_A-v_A^{\mathrm{ref}}),\kappa\eta\}$, \quad $h\gets v_A$
        \State $\eta\gets\eta'$ (biobjective) or $\eta\gets\max\{\eta,\eta'\}$ (multiobjective)
    \Else
        \State $\eta\gets\beta\eta$
    \EndIf
\EndFor
\end{algorithmic}
\end{algorithm}

Each phase tracks the lexicographically best raw pair $(v_A,v_B)$
(biobjective) or vector $F(z^{(k)})$ (multiobjective).  On improvement,
$I_k$ is the decrease in the first component that changes.  It is zero
on the first call and whenever the incumbent is unchanged.  A total
improvement below $\xi$ over $W$ consecutive iterations signals stagnation.

\subsubsection{Iterative Biobjective Method}
\label{sec:method-iterative-bicriteria}

A single phase uses $A=\sum_{j\in J}c_jp_j$ for a set $J$ of primary
penalties with fixed $c_j>0$.  The original cost and any remaining
penalties at fixed weights form $B$.  We fix $v_A^{\mathrm{ref}}=\min_{\mathcal Z} A$
and initialize $v_B^{\mathrm{ref}}$ with an estimate of the least $B$
at $A=v_A^{\mathrm{ref}}$.  Repair can lower $v_B^{\mathrm{ref}}$.
The multiplier can decrease, even to zero when an accepted pair has
$v_B=v_B^{\mathrm{ref}}$.

For a repaired reference with $v_A^{\mathrm{ref}}=0$, the breakpoint
$(v_B^{\mathrm{ref}}-v_B)/v_A$ is analogous to the ratio used by
\textcite[Eqs.~(6)--(8)]{vandenheuvel2026knapsack} to bound a knapsack
penalty.  In general, the initial estimate may fall below the secondary
optimum, and attaining $v_A^{\mathrm{ref}}$ alone does not certify
secondary optimality.

\subsubsection{Iterative Multiobjective Method}
\label{sec:method-iterative-multicriteria}

We first sample $G_1=F_1$.  At each stage $\ell=2,\ldots,L$, the last
raw representative $z^-$ of the preceding stage initializes the phase,
\begin{equation}
    (A,B)=(G_{\ell-1},F_\ell),\qquad
    (v_A^{\mathrm{ref}},v_B^{\mathrm{ref}})=\bigl(G_{\ell-1}(z^-),F_\ell(z^-)\bigr).
    \label{eq:iterative-multicriteria-translation}
\end{equation}
Repair can now lower $v_A^{\mathrm{ref}}$ even if $v_B^{\mathrm{ref}}$ increases.  A breakpoint update
requires $v_B<v_B^{\mathrm{ref}}$ and $v_A<h$, and $\eta$ never decreases within a phase.

We set $G_\ell=\eta G_{\ell-1}+F_\ell$ using the last tested multiplier,
even when a stopping limit ends the phase.  The exact construction in
\cref{cor:one-direction-multicriteria} uses the preceding minimum and
strictly increases the stopping weight.  With samples, an inaccurate
reference or insufficient weight can compromise earlier priorities
(\cref{app:inexact-transfer}).

\subsection{Modified Nelder--Mead Penalty Search}
\label{sec:modified-simplex}

We modify the parameterization, vertex ranking, and centroid of the
Nelder--Mead method \parencite{nelder1965simplex}.
\Textcite{kuriger2011lexicographic} use lexicographic comparisons in
simulation optimization, and \textcite{montanez2024unbalanced} tune
QUBO penalties with Nelder--Mead on instances with known optima.
We rank trial solutions lexicographically on the instance being solved,
without requiring its optimum.

Each vertex $\boldsymbol\theta\in\mathbb R^m$ encodes nonnegative penalties
$\lambda_j=\theta_j^2$.  For initial penalties $\boldsymbol\lambda^0>0$,
let $\theta_j^{\mathrm{init}}=\sqrt{\lambda_j^0}$.  We first evaluate
the $m$ vertices obtained by multiplying one component of
$\boldsymbol\theta^{\mathrm{init}}$ at a time by $q\in(0,1)$, scaling
that penalty by $q^2$.  We evaluate $\boldsymbol\theta^{\mathrm{init}}$
last.  For each trial we store
$\Phi(\boldsymbol\theta)=F(\widehat z)$ using the raw or repaired
representative of \eqref{eq:sampled-representatives}.  Repeated trials
at the same vertex can yield different merits.

We order the vertices $\boldsymbol\theta_0,\ldots,\boldsymbol\theta_m$
by stored merit from best to worst.  Standard Nelder--Mead reflects
the worst vertex through the centroid of the opposite face.  We use
the centroid of all $m+1$ vertices, including the worst,
\begin{equation}
    \bar{\boldsymbol\theta}
      =\frac{1}{m+1}\sum_{i=0}^{m}\boldsymbol\theta_i.
    \label{eq:implemented-centroid}
\end{equation}
For fixed vertices, changes in ranking can alter the reflection
direction but leave this centroid unchanged.
\Textcite{kumbhar2026oversampling} also average all vertices under
different acceptance rules, while other variants use perturbed or
weighted centroids \parencite{fajfar2019perturbed,gunel2024weighted}.

For $\alpha>0$, $\gamma_{\mathrm{NM}}>1$, and $\rho,\sigma\in(0,1)$, the reflection,
expansion, contraction, and shrinkage steps are
\[
  \begin{aligned}
    \boldsymbol\theta^{\mathrm r}
      &=\bar{\boldsymbol\theta}+\alpha(\bar{\boldsymbol\theta}-\boldsymbol\theta_m),
    &\boldsymbol\theta^{\mathrm e}
      &=\bar{\boldsymbol\theta}+\gamma_{\mathrm{NM}}(\boldsymbol\theta^{\mathrm r}-\bar{\boldsymbol\theta}),\\
    \boldsymbol\theta^{\mathrm c}
      &=\bar{\boldsymbol\theta}+\rho(\boldsymbol\theta^{\mathrm w}-\bar{\boldsymbol\theta}),
    &\boldsymbol\theta_i^{\mathrm s}
      &=\boldsymbol\theta_0+\sigma(\boldsymbol\theta_i-\boldsymbol\theta_0),
      \quad i=1,\ldots,m.
  \end{aligned}
\]
If reflection improves on the best vertex, we evaluate expansion and
replace the worst vertex by the better trial, preferring reflection on
a tie.  Otherwise, we accept reflection if it improves on the
second-worst vertex.  In all remaining cases, let $\boldsymbol\theta^{\mathrm w}$
be the better of the reflected and old worst vertices, keeping the old
vertex on a tie.  We accept contraction if it improves on
$\boldsymbol\theta^{\mathrm w}$ and shrink the simplex otherwise.

We apply the stagnation test of \cref{sec:method-iterative} to the best
stored merit.  After initialization and each iteration, we also stop if
\begin{equation}
    s_\Theta^2=\frac{1}{m}\sum_{i=0}^m
      \lVert\boldsymbol\theta_i-\bar{\boldsymbol\theta}\rVert_2^2<\tau_{\mathrm{NM}}.
    \label{eq:simplex-dispersion}
\end{equation}
Shrinkage multiplies $s_\Theta^2$ by $\sigma^2$.  Each iteration
retains the best vertex, so the best stored merit cannot worsen.
Initialization requires $m+1$ calls.  Each iteration evaluates at most
two trials and, on shrinkage, $m$ additional vertices.  A limit of
$K$ iterations therefore allows at most $(m+1)+K(m+2)$ calls.

We treat this variant as a heuristic since even standard Nelder--Mead can
converge to a nonstationary point \parencite{lagarias1998neldermead,mckinnon1998neldermead}
and the stochastic analysis of \textcite{chang2012stochastic} requires
additional sampling and global search mechanisms.

\section{Unit Commitment Problem}
\label{sec:ucp}

\subsection{MILP and QUBO Formulations}
\label{sec:ucp-formulations}

Following \textcite{halffmann2023}, we schedule thermal units
$\mathcal I=\{1,\ldots,I\}$ over periods $\mathcal T=\{1,\ldots,T\}$
to meet residual demand $rd_t$.  In our experiments, $rd_t$ equals the
recorded demand because generation from other sources is zero.
Unit $i$ has nonnegative variable and start-up costs $varcost_i$ and
$startcost_i$, generation limits $0\leq mingen_i\leq maxgen_i$, and
positive integer minimum up- and down-times $minup_i$ and $mindown_i$.

The reference MILP uses continuous generation $gen_{t,i}$ and binary
commitment, start-up, and shutdown indicators $on_{t,i}$, $start_{t,i}$,
and $stop_{t,i}$.  All units are initially offline ($on_{0,i}=0$) and
available to start in period~1.  Minimum times apply only within the
horizon.

For $t\in\mathcal T$ and $i\in\mathcal I$, the reference MILP is
\begin{mini*}[2]
    {}{\sum_{t,i}\bigl(varcost_i\,gen_{t,i}+startcost_i\,start_{t,i}\bigr)}{}{}
    \addConstraint{\sum_i gen_{t,i}}{=rd_t,}{\quad\forall t,}
    \addConstraint{mingen_i\,on_{t,i}}{\leq gen_{t,i}\leq maxgen_i\,on_{t,i},}{\quad\forall t,i,}
    \addConstraint{on_{t,i}-on_{t-1,i}}{=start_{t,i}-stop_{t,i},}{\quad\forall t,i,}
    \addConstraint{start_{t,i}+stop_{t,i}}{\leq 1,}{\quad\forall t,i,}
    \addConstraint{\sum_{\tau=\max\{1,t-minup_i+1\}}^t start_{\tau,i}}{\leq on_{t,i},}{\quad\forall t,i,}
    \addConstraint{\sum_{\tau=\max\{1,t-mindown_i+1\}}^t stop_{\tau,i}}{\leq 1-on_{t,i},}{\quad\forall t,i,}
    \addConstraint{on_{t,i},start_{t,i},stop_{t,i}}{\in\{0,1\},}{\quad\forall t,i,}
    \addConstraint{gen_{t,i}}{\in\mathbb R_{\geq 0}}{\quad\forall t,i.}
\end{mini*}

We adapt the QUBO of \textcite{halffmann2023} and encode generation
above the committed minimum using the bounded binary expansion of
\textcite[Section~2.4]{lucas2014ising}.  For a generation
step $step_i>0$ ($step_i=1$ in the experiments), let
$n_i=\lfloor(maxgen_i-mingen_i)/step_i\rfloor$ and
$d_i=\lceil\log_2(n_i+1)\rceil$.  We encode generation as
\[
  \widehat{gen}_{t,i}=mingen_i\,on_{t,i}
       +\sum_{k=1}^{d_i}v_{i,k}\,gen_{t,i,k},
  \qquad
  v_{i,k}=step_i
  \begin{cases}
    2^{k-1}, & k<d_i,\\
    n_i+1-2^{d_i-1}, & k=d_i.
  \end{cases}
\]
The $d_i$ bits represent every increment from $0$ to $n_i$ steps above
the committed minimum, with no bits needed when $n_i=0$.

The binary state $z$ contains $N_Q=T(2I+\sum_i d_i)$ commitment,
start-up, and generation-level bits.  We eliminate the shutdown variables
by setting $s_{1,i}=0$ and $s_{t,i}=start_{t,i}+on_{t-1,i}-on_{t,i}$
for $t\geq2$.  When the start-up indicators are correct, $s_{t,i}$ indicates
a shutdown.  The remaining periods to check for a minimum time of $h$
are $W_t(h)=\{\tau\in\mathcal T:t<\tau<t+h\}$.

The economic cost and the five unweighted penalties are
\begin{align*}
    C_{\mathrm{UCP}}(z)
      &=\sum_{t,i}\bigl(varcost_i\,\widehat{gen}_{t,i}
                       +startcost_i\,start_{t,i}\bigr),\\
    P_a(z)&=\sum_t\left(\sum_i\widehat{gen}_{t,i}-rd_t\right)^2,\\
    P_b(z)&=\sum_{t,i}\bigl[on_{t,i}(1-on_{t-1,i})
                 +start_{t,i}(1+2on_{t-1,i}-2on_{t,i})\bigr],\\
    P_c(z)&=\sum_{t,i}start_{t,i}
             \sum_{\tau\in W_t(minup_i)}(1-on_{\tau,i}),\\
    P_d(z)&=\sum_{t,i}s_{t,i}
             \sum_{\tau\in W_t(mindown_i)}on_{\tau,i},\\
    P_e(z)&=\sum_{t,i}(1-on_{t,i})\sum_{k=1}^{d_i}gen_{t,i,k}.
\end{align*}
Here $P_a$ measures demand imbalance, $P_b$ penalizes inconsistent
starts, $P_c$ and $P_d$ account for minimum up- and down-times, and
$P_e$ penalizes generation bits assigned to offline units.

Only a missed start at $t\geq2$ gives $s_{t,i}=-1$, adding one to $P_b$
and at worst $-(D-1)$ to $P_d$ since $|W_t(mindown_i)|\leq D-1$ for
$D=\max_i mindown_i$.  Thus, for any integer $\chi\geq D$, the technical
penalty $\chi(P_b+P_e)+P_c+P_d$ is a nonnegative integer and vanishes
exactly when $P_b=P_c=P_d=P_e=0$.

We assign the common weight $\lambda_c=\lambda_d=\lambda_{c+d}$ to
both minimum-time penalties.  In priority order, the vector of penalty factors
is $\boldsymbol{\lambda}=(\lambda_e,\lambda_b,\lambda_{c+d},\lambda_a)^\top
\in\mathbb R_{\geq0}^4$.  The objective in
\eqref{eq:compact-penalized-qubo} becomes
\begin{equation}
    Q_{\boldsymbol{\lambda}}(z)=\lambda_eP_e(z)+\lambda_bP_b(z)
      +\lambda_{c+d}\bigl(P_c(z)+P_d(z)\bigr)+\lambda_aP_a(z)
      +C_{\mathrm{UCP}}(z).
    \label{eq:weighted-qubo}
\end{equation}
Since $P_b=0$ ensures $P_d\geq0$, we give start-up consistency priority
over minimum times.  The multiobjective methods introduce the criteria
in the order
\begin{equation}
    \mathcal L(z)=\bigl(P_e(z),P_b(z),P_c(z)+P_d(z),P_a(z),
                       C_{\mathrm{UCP}}(z)\bigr).
    \label{eq:penta-merit}
\end{equation}
The simplex search ranks its vertices by the same lexicographic order.
The biobjective method groups the technical penalties and fixes the
demand weight (\cref{sec:study-methods}).

\subsection{Repair by Merit-Order Dispatch}
\label{sec:ucp-repair}

Full repair $R$ first turns on any unit with an active generation-level
bit and leaves all other commitments unchanged.  For the corrected
commitment $u$, the generation limits in period $t$ are
$L_t(u)=\sum_i mingen_i\,u_{t,i}$ and $U_t(u)=\sum_i maxgen_i\,u_{t,i}$.
Starting at minimum output with residual demand $r_t=rd_t-L_t(u)$,
we visit committed units in increasing lexicographic order of
$(varcost_i,mingen_i,maxgen_i,i)$.  Within each unit we consider the
increments $v_{i,k}$ in decreasing order, breaking ties by a fixed bit
order, and set
\begin{equation}
    gen_{t,i,k}=\mathbf{1}\{v_{i,k}<r_t+step_i/2\},
    \qquad r_t\leftarrow r_t-v_{i,k}gen_{t,i,k}.
    \label{eq:demand-repair}
\end{equation}
Finally, we set $start_{t,i}=\mathbf{1}\{u_{t,i}>u_{t-1,i}\}$ with
$u_{0,i}=0$.

On a common grid, \eqref{eq:demand-repair} accepts exactly the
increments that fit the residual.  Whenever an increment is skipped,
the remaining bits of that unit can represent every smaller nonnegative
grid value.  Thus cheaper units supply as much of the residual as
possible before costlier units are used.  Repair sets $P_e=P_b=0$.
If both already vanish, commitments and starts remain unchanged, so
$P_c+P_d$ is fixed.  Together with the fixed tie breaking, this
merit-order dispatch gives the following result directly.

\begin{proposition}[Dispatch at fixed commitment]
\label{prop:ucp-repair}
Suppose $step_i=\Delta>0$ for all units and all generation limits
and demands are multiples of $\Delta$.  For the corrected
commitment $u$, full repair meets demand whenever possible and otherwise
produces the nearer of $L_t(u)$ and $U_t(u)$ in each period.  Among all
continuous dispatches respecting these totals and the generation limits
for $u$, it minimizes cost.  Moreover,
$\mathcal L(R(z))\preceq_{\mathrm{lex}}\mathcal L(z)$ and $R(R(z))=R(z)$.
\end{proposition}

Repair does not guarantee feasibility, since minimum times may still
be violated and demand may lie outside the available generation range.
During calibration, the biobjective method uses only consistency repair,
which corrects commitments and starts but skips \eqref{eq:demand-repair}.
For all methods, we use full repair when reporting repaired schedules.

\section{Computational Study}
\label{sec:computational-study}

We evaluate the methods of \cref{sec:penalty-calibration-methods} on
185 semi-synthetic UCP instances with two to twelve units and three
to 24 periods.  We test five fleets for each of the 37 combinations
of unit count and horizon length.  The QUBOs have 24 to 738 logical
bits.  On this grid, the minimum operating cost over all fully
feasible binary states equals the MILP optimum
(\cref{prop:ucp-repair}).  Our
\href{https://github.com/GrafFenryl/EnerQuant-Penalty-Factor-Optimization/}{companion repository}
provides the instances and code for evaluating schedules
(\cref{sec:study-instances}).

We test five implementations of the four methods on a D-Wave Advantage
QPU, running modified Nelder--Mead with and without repair during
calibration.  We compare them with a single QPU call at fixed penalties
and a classical Nelder--Mead variant that samples commitments at random.
Gurobi supplies the MILP reference costs.

For the main comparison, we apply full repair (\cref{sec:ucp-repair})
to every sample and select the best schedule across all calls with
strictly positive weights.  We rank schedules first by technical violations,
then by demand violations, and finally by operating cost.  We report feasibility
and combined CPU and QPU time, excluding embedding time, over all
instances.  Only fully feasible schedules enter the cost comparison
with the MILP.  To assess solver accuracy (\cref{sec:inexact-calibration}),
we measure how closely raw samples approach the minimum of each weighted
QUBO.  \Cref{app:experimental-setup} details the experimental procedures.

\subsection{Overall Method Comparison}
\label{sec:study-results}
\label{sec:method-comparison}

The iterative biobjective method with repair and Nelder--Mead with
repair each find feasible schedules for 182 of the 185 instances,
the highest coverage among the QPU methods
(\cref{tab:overall-method-comparison}).  Biobjective calibration is
faster, with a median compute time of $1.30\,\mathrm{s}$ compared
with $4.38\,\mathrm{s}$ for Nelder--Mead.  Nelder--Mead achieves the
smallest median cost gap ($31.01\%$) and returns the cheaper schedule
on 144 of the 180 instances for which both methods find feasible schedules.

\begin{table}[!htbp]
  \centering
  \caption{Comparison of the seven methods after full repair and
  selection across eligible calls.  Median gaps use the $n$ fully
  feasible instances.  Times cover all 185 instances and exclude
  embedding and communication.  The time for fixed penalties is
  an estimate.}
  \label{tab:overall-method-comparison}
  \small
  \begin{tabularx}{\linewidth}{@{}>{\raggedright\arraybackslash}Xrrrrr@{}}
    \toprule
    Method & \shortstack{Technical\\feas. [\%]}
    & \shortstack{Demand\\feas. [\%]}
    & \shortstack{Full\\feas. [\%]}
    & \shortstack{Feasible gap\\median [\%] $(n)$}
    & \shortstack{CPU+QPU time\\median $[Q_1,Q_3]$ [s]} \\
    \midrule
    Fixed penalties & 77.30 & 100.00 & 77.30 & $35.32\,(143)$ & $0.046\,[0.035,0.061]$ \\

    Fixed multiobj.          & 85.41  & 99.46  & 85.41
      & $41.55\,(158)$ & $0.92\,[0.76,1.18]$ \\
    Iter. biobj. + repair    & 98.92  & 99.46  & 98.38
      & $44.76\,(182)$ & $1.30\,[0.92,1.97]$ \\
    Iter. multiobj. + repair & 97.30  & 100.00 & 97.30
      & $40.28\,(180)$ & $3.39\,[2.03,5.36]$ \\
    Nelder--Mead             & 96.22  & 100.00 & 96.22
      & $33.18\,(178)$ & $1.76\,[1.35,2.23]$ \\
    Nelder--Mead + repair    & 98.38  & 100.00 & 98.38
      & $31.01\,(182)$ & $4.38\,[2.81,6.10]$ \\
    \midrule
    Random NM + repair       & 100.00 & 99.46  & 99.46
      & $36.77\,(184)$ & $4.13\,[2.50,5.99]$ \\
    \bottomrule
  \end{tabularx}
\end{table}

Costs below the MILP reference always indicated infeasibility.
Across the $7\times185=1{,}295$ method--instance pairs, full repair
reduced the number of such selections from 263 ($20.3\%$) to zero
when using all eligible calls and from 300 ($23.2\%$) to three
($0.2\%$) when using only the last eligible call
(\cref{sec:study-metrics}).

Coverage also affects the median gap.
Table~\ref{tab:appendix-instance-medians} and
\cref{fig:method-size-heatmaps} in \cref{app:instance-size-medians}
compare all seven methods at all 37 sizes.  The table gives medians
over all five fleets, including infeasible selections.  The figure
shows cost gaps for feasible schedules only.
Fixed penalties are fastest but cover mainly smaller instances.
The 143 successes have medians of four units and nine periods,
compared with eight units and 15 periods for the 42 failures.
Fixed penalties cover all
five fleets at 24 sizes, compared with 34 each for biobjective
calibration and Nelder--Mead with repair.  At twelve units and nine
periods, the fixed-penalty gap of $184.14\%$ represents just one fleet.

On the same 143 instances, iterative multiobjective calibration with
repair reduces the median gap from $35.32\%$ to $32.26\%$.  Its 37
additional successes have a median gap of $69.53\%$, raising the
overall median to $40.28\%$.  Relative to the fixed multiobjective
method, the iterative variant increases coverage from 158 to 180
instances and reduces the median read count from $5{,}000$ to
$2{,}900$.  On the 156 common successes, it lowers the median gap
from $41.43\%$ to $35.93\%$ and returns the cheaper schedule in 118 cases.

Randomized Nelder--Mead with repair achieves the highest coverage
($184/185$).  In 111 feasible schedules, only one unit is ever
offline, for one period at either end of the horizon.  This limits
switching but requires starting every unit.  \Textcite[Table~1]{kuzel2026cardinality}
also found random starts competitive when comparing steepest descent
from random states and QPU reads.

The randomized variant has a larger median gap than QPU-based
Nelder--Mead with repair ($36.77\%$ versus $31.01\%$).  The variants
differ in both coverage and median sample count ($3{,}200$ versus
$5{,}000$), so we cannot attribute this difference to the sampler
alone.  At twelve units and nine periods, the apparent advantage of
random sampling in \cref{fig:method-size-slices}b disappears on the
four fleets it covers.  Their median gaps are $85.42\%$ for random
sampling, $85.10\%$ for biobjective calibration, and $84.99\%$ for
QPU-based Nelder--Mead with repair.

\begin{figure}[!htbp]
  \centering
  \includegraphics[width=0.91\linewidth]{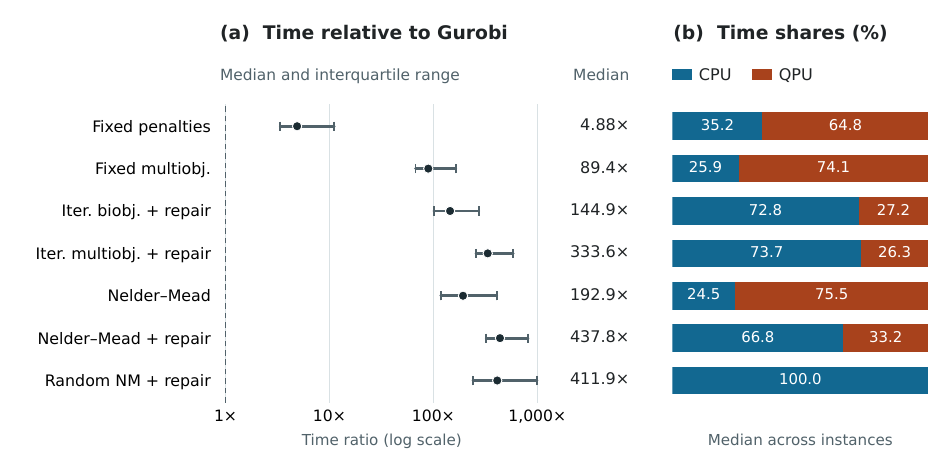}
  \caption{Compute time over 185 instances.  Panel (a) shows the median
  and interquartile range of each method's compute time divided by
  Gurobi's MILP solve time.  Panel (b) shows the median CPU and QPU
  shares of compute time.}
  \label{fig:method-timing}
\end{figure}

Gurobi's median MILP solve time was $0.010\,\mathrm{s}$ with an
interquartile range of $[0.004,0.016]\,\mathrm{s}$.  Gurobi was
faster than all seven methods on every instance (\cref{fig:method-timing}a),
even excluding embedding and communication (\cref{app:hardware-overhead}).
For QPU-based Nelder--Mead, repair guidance raised the median CPU
share of compute time from $24.5\%$ to $66.8\%$
(\cref{fig:method-timing}b) and the postprocessing share from
$12.5\%$ to $55.1\%$.  The latter reached $84.5\%$ for the
randomized variant.

\subsection{Effect of Instance Size and Evaluation Budget}
\label{sec:study-budget}

\begin{figure}[!htbp]
  \centering
  \includegraphics[width=\linewidth]{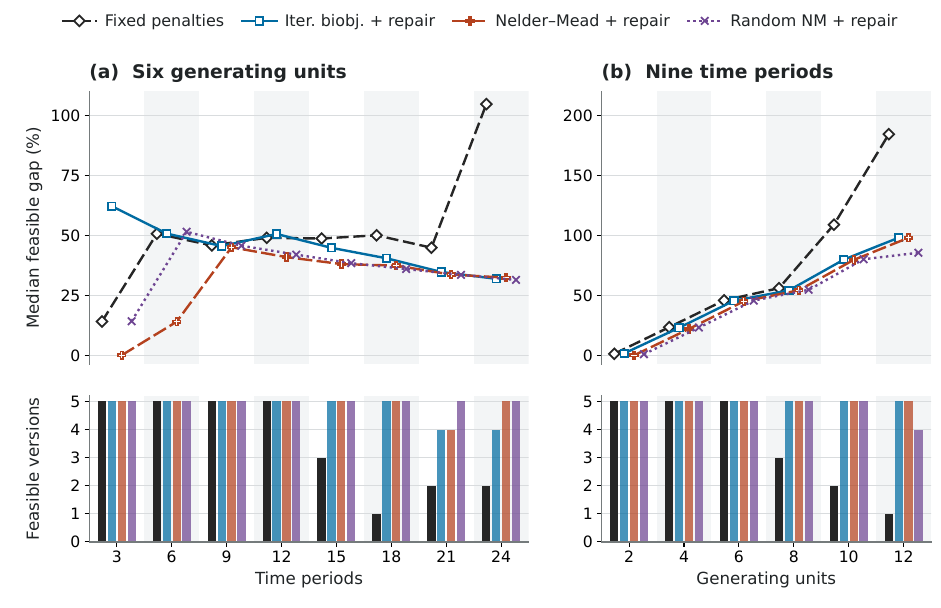}
  \caption{Effect of horizon (a) and fleet size (b).  Six units and
  nine periods allow the other dimension to span its full range
  (\cref{tab:retained-instance-grid} in \cref{sec:study-instances}).
  Markers show median gaps over the feasible versions counted below.
  The upper scales differ.}
  \label{fig:method-size-slices}
\end{figure}

We now compare the two QPU methods with the highest coverage.
For a fixed horizon of nine periods, both find feasible schedules
for all five fleets at every tested unit count
(\cref{fig:method-size-slices}b).  Yet as the fleet grows from two
to twelve units, the median gap rises steadily from $1.61\%$ to
$97.98\%$ for biobjective calibration and from $0.00\%$ to $97.90\%$
for Nelder--Mead.  Feasibility alone thus conceals a substantial
deterioration in cost.

At six units, the median gap varies nonmonotonically with the horizon
(\cref{fig:method-size-slices}a).  Nelder--Mead has its largest
advantage at three periods ($0.05\%$ versus $62.08\%$).  At 24 periods,
the two methods attain the same median gap of $31.84\%$ on the four
instances feasible for both.

\begin{figure}[!htbp]
  \centering
  \includegraphics[width=\linewidth]{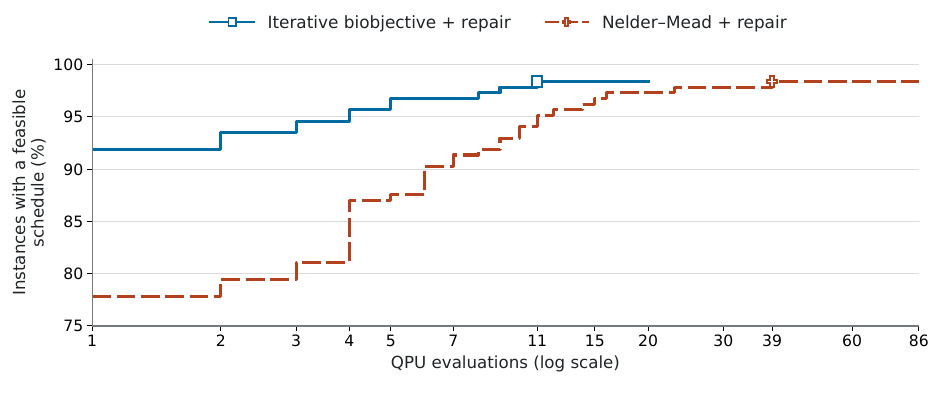}\par
  \smallskip
  \includegraphics[width=\linewidth,trim=0 0 0 21bp,clip]{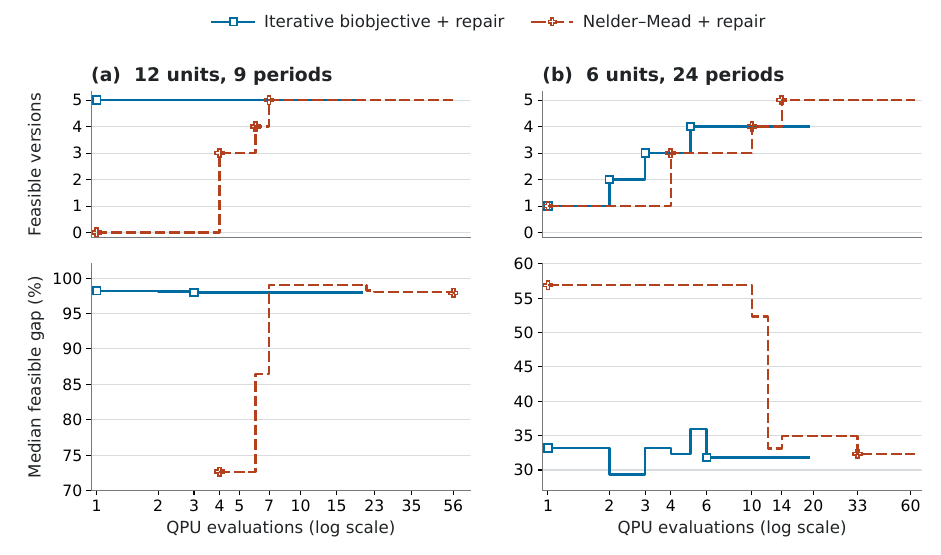}
  \caption{Feasibility and cost over successive QPU evaluations.
  The top plot shows cumulative coverage over all 185 instances.
  Open markers indicate the first call at which each method reaches
  its final coverage.  The lower panels show coverage and median
  gap for two sizes, each with five versions.  All calls count toward
  the budget.  We retain the best repaired schedule from eligible
  calls, including after a run stops.  A version enters the median
  with its first feasible schedule.}
  \label{fig:method-progress}
\end{figure}

Biobjective calibration also finds feasible schedules earlier.
With 100 reads per call, it covers 170 instances on the first call,
compared with 144 for Nelder--Mead.  The two methods reach $95\%$
coverage after four and eleven calls, respectively.  Biobjective calibration
reaches its final coverage of 182 instances after eleven calls,
and Nelder--Mead reaches the same coverage after 39 calls
(\cref{fig:method-progress}, top).  We count all five calls used to
initialize the simplex.  Subsequent iterations may each require
several evaluations.

\begin{table}[!htbp]
  \centering
  \caption{Evaluations per run over 185 instances.  The last column
  gives the median upper bound for the corresponding exact search
  in \cref{sec:penalty-calibration-lexicographic}.  The observed counts and the bound for
  the iterative multiobjective method include the initial call.}
  \label{tab:method-call-counts}
  \small
  \begin{tabular*}{\linewidth}{@{\extracolsep{\fill}}lrrrr@{}}
    \toprule
    & \multicolumn{3}{c}{Observed evaluations} & Exact search \\
    \cmidrule(lr){2-4}
    Method & Minimum & Median & Maximum & Median bound \\
    \midrule
    Fixed penalties & 1 & 1 & 1 & -- \\
    Fixed multiobjective & 5 & 5 & 5 & -- \\
    Iterative biobjective with repair & 5 & 12 & 20 & 37 \\
    Iterative multiobjective with repair & 8 & 29 & 46 & 56 \\
    Nelder--Mead & 19 & 45 & 71 & -- \\
    Nelder--Mead with repair & 24 & 50 & 86 & -- \\
    Randomized Nelder--Mead with repair & 22 & 32 & 69 & -- \\
    \bottomrule
  \end{tabular*}
\end{table}

The iterative biobjective and multiobjective methods used medians of
12 and 29 calls, respectively (\cref{tab:method-call-counts}).
The median bounds for exact solves are 37 by
\cref{prop:one-direction-dichotomic-search} and 56 after adding the initial
call to \eqref{eq:multicriteria-call-bound}.  \Cref{app:oracle-study}
describes how we compute the criterion ranges for these bounds.
Every run stayed within the total bound for its instance.  The
biobjective cap of 20 calls is below the smallest bound of 25.
In the multiobjective method, four demand phases and two cost phases
reached the cap and exceeded their individual bounds.  Fewer calls
in other phases offset these excesses.  The bounds serve as benchmarks
here because they assume exact solves and valid references.

Additional calls can improve costs even after coverage stabilizes.
With six units and 24 periods, Nelder--Mead finds a feasible schedule
for the fifth fleet at call 14 and reduces the median gap from
$34.91\%$ to $32.35\%$ by call 33
(\cref{fig:method-progress}, lower right).
\Cref{fig:method-instance-progress} in \cref{app:instance-size-medians}
traces this change to a single fleet.  With twelve units and nine periods, the median
gap for Nelder--Mead initially rises from $72.66\%$ to $99.03\%$ as
coverage grows from three to five fleets.  The set of contributing
fleets changes even though each fleet retains its best schedule.
Once all five fleets contribute, the gap falls only to $97.90\%$.
Biobjective calibration covers all five on the first call and
reduces the median gap from $98.21\%$ to $97.98\%$.

\subsection{Effect of Repair and Retention of Earlier Solutions}
\label{sec:repair-comparison}

How much of the observed feasibility can we attribute to repair?
We first compare the schedules returned by all seven methods.
Holding the search trajectory fixed, we compare the last eligible
call before and after full repair and then include repaired samples
from earlier calls (\cref{tab:nm-repair-comparison}).  In each case,
we check every sample for feasibility (\cref{sec:study-metrics}) and
select the least-cost feasible schedule whenever one exists.

Of the $7\times185=1{,}295$ method--instance pairs, only 62 yield a
fully feasible raw schedule in the last eligible call.  Repair raises
this count to $1{,}073$.  On the original 62 pairs, the median gap
falls from $31.41\%$ to $24.44\%$, with improvements on 58 pairs and
zero gaps on the remaining four.  The $1{,}011$ newly feasible pairs
have a median gap of $43.19\%$, which explains why the pooled median
rises to $42.08\%$.

\begin{table}[!htbp]
  \centering
  \caption{Effect of full repair and retention of earlier schedules.
  For each method, $n$ counts the instances with a feasible schedule
  among 185.  The median gap uses those $n$ instances.  The last row
  pools the individual gaps across methods.}
  \label{tab:nm-repair-comparison}
  \small
  \begin{tabular*}{\linewidth}{@{\extracolsep{\fill}}lrrrrrr@{}}
    \toprule
    & \multicolumn{2}{c}{Last iteration--original}
    & \multicolumn{2}{c}{Last iteration--repaired}
    & \multicolumn{2}{c@{}}{Overall best--repaired} \\
    \cmidrule(lr){2-3}\cmidrule(lr){4-5}\cmidrule(l){6-7}
    Method & $n$ & Median gap [\%] & $n$ & Median gap [\%] & $n$ & Median gap [\%] \\
    \midrule
    Fixed penalties          &  3 & 32.51 &   143 & 35.32 &   143 & 35.32 \\
    Fixed multiobj.          & 18 & 11.07 &   158 & 41.55 &   158 & 41.55 \\
    Iter. biobj. + repair    & 11 & 40.25 &   175 & 50.29 &   182 & 44.76 \\
    Iter. multiobj. + repair & 19 & 28.37 &   167 & 48.48 &   180 & 40.28 \\
    Nelder--Mead             & 11 & 34.36 &   146 & 39.08 &   178 & 33.18 \\
    Nelder--Mead + repair    &  0 &    -- &   165 & 36.17 &   182 & 31.01 \\
    Random NM + repair       &  0 &    -- &   119 & 45.48 &   184 & 36.77 \\
    \midrule
    All methods              & 62 & 31.41 & 1,073 & 42.08 & 1,207 & 37.48 \\
    \bottomrule
  \end{tabular*}
\end{table}

Retaining earlier repaired schedules adds 134 feasible pairs, 65 of
them for randomized Nelder--Mead.  Of the $1{,}073$ pairs already
feasible after repair of the last call, 597 benefit from a cheaper
schedule found earlier.  The median gap over these $1{,}073$ pairs
falls from $42.08\%$ to $35.77\%$.  Keeping the best repaired schedule
so far requires no additional QPU calls.

Repair can also guide calibration.  Both QPU-based Nelder--Mead
variants use the same post hoc repair, but only one uses repaired
samples to guide the simplex.  Doing so raises coverage from 178 to
182 instances (\cref{tab:overall-method-comparison}).  On the 176
instances for which both variants find feasible schedules, repaired
samples yield the smaller gap in 99 cases and raw samples in 53.
The two variants tie in the remaining 24 cases.  This improvement comes
at a median compute time of $4.38\,\mathrm{s}$ compared with
$1.76\,\mathrm{s}$ for raw guidance.

In a second step, we extend the analysis from the selected schedules
to all $3{,}233{,}000$ reads from the five QPU searches, including
calls with inactive criteria.  Full repair increases the share of
feasible reads from $0.06\%$ to $29.15\%$ (\cref{tab:repair-reads}).

\begin{table}[!htbp]
 \centering
 \caption{Effect of full repair on individual QPU reads, including
 repeated samples.  The last column counts reads for which repair
 increased the QUBO energy at the weights used in that call.}
 \label{tab:repair-reads}
 \small
 \begin{tabular*}{\linewidth}{@{\extracolsep{\fill}}lrrrr@{}}
 \toprule
 Method & Reads & Raw feasible & Repaired feasible & Energy rose\\
 \midrule
 Fixed multiobj. & 754,000 & 1,266 & 192,958 & 0\\
 Iter. biobj. + repair & 241,100 & 22 & 95,889 & 64\\
 Iter. multiobj. + repair & 521,500 & 175 & 160,896 & 73,995\\
 Nelder--Mead & 816,200 & 494 & 204,218 & 61,779\\
 Nelder--Mead + repair & 900,200 & 58 & 288,399 & 397,110\\
 \midrule
 Total & 3,233,000 & 2,015 & 942,360 & 532,948\\
 \bottomrule
 \end{tabular*}
\end{table}

As predicted by \cref{prop:ucp-repair}, full repair never worsens
the lexicographic objective $\mathcal L$.  It strictly improves
$\mathcal L$ on $3{,}232{,}675$ reads and leaves it unchanged on 325.
On $532{,}948$ reads ($16.48\%$), this improvement comes with an
increase in weighted energy.  We therefore use the raw samples to
assess how accurately the QPU solved each weighted problem.

\FloatBarrier

\subsection{Penalty Thresholds and Sampling Error}
\label{sec:empirical-calibration}

A technical violation can arise because the penalty is too small
or because the sampler misses the minimum of the weighted QUBO.
For call $k$, the additive error $e_k$ is the lowest raw sample energy
minus $\min_z Q_k(z)$.  Dynamic programming gives the minimum for all
$5{,}266$ calls on two-unit instances, and matching bounds give another
$2{,}332$ minima on larger instances (\cref{app:oracle-study}).
A \emph{hit} attains the minimum.  Any state below the lowest sampled
energy proves a \emph{miss}.  Other calls remain \emph{unresolved}.

Across the five QPU searches, the best sample missed the minimum
in at least $24{,}052$ of $25{,}715$ calls ($93.53\%$), including
all $2{,}411$ biobjective calls (\cref{tab:archive-checks}).
On two-unit instances, 280 of the 349 hits occurred with at least
one zero weight.  With strictly positive weights, only 69 of
$4{,}843$ calls ($1.42\%$) attained the minimum.

How far were the best samples from the minimum?  We express $e_k$
as a percentage of $S_k$, the sum of the absolute nonconstant QUBO
coefficients after collecting like terms.  Rescaling all weights by
the same positive factor leaves $e_k/S_k$ unchanged.  Across the
$24{,}052$ proven misses, the median lies between $0.0737\%$ and
$0.2120\%$.  For the $4{,}917$ misses on two-unit instances, it is
$0.1105\%$.  Thus, in half of these calls, the error was about $0.11\%$
of $S_k$ or less.  Since $S_k$ is an upper bound on the energy range
and can greatly exceed it, a small percentage can still correspond
to substantial differences in schedules and operating costs.

\begin{table}[!htbp]
  \centering
  \caption{Accuracy of weighted solves before repair.  For proven
  misses we report bounds on the median of $100e_k/S_k$ across all
  instances and its value for two units.  Only the column marked
  \emph{positive} restricts calls to strictly positive weights.}
  \label{tab:archive-checks}
  \small
  \setlength{\tabcolsep}{1.7pt}
  \begin{tabular*}{\linewidth}{@{\extracolsep{\fill}}lrrrrrrrr@{}}
    \toprule
    & \multicolumn{5}{c}{All 185 instances}
    & \multicolumn{3}{c@{}}{40 two-unit instances}\\
    \cmidrule(lr){2-6}\cmidrule(l){7-9}
    Method & Calls & Hits & Misses & Unresolved
    & \shortstack{Median error\\bounds [\%]}
    & \shortstack{Hits/calls\\(all)}
    & \shortstack{Hits/calls\\(positive)}
    & \shortstack{Median\\error [\%]}\\
    \midrule
    Fixed multiobj. & 925 & 349 & 576 & 0 & $[0.0267,0.0275]$ & 116/200 & 2/40 & 0.0166\\
    Iter. biobj. + repair & 2,411 & 0 & 2,411 & 0 & $[0.0912,0.0930]$ & 0/463 & 0/463 & 0.0782\\
    Iter. multiobj. + repair & 5,215 & 826 & 4,279 & 110 & $[0.0566,0.0822]$ & 170/862 & 4/599 & 0.0647\\
    Nelder--Mead & 8,162 & 12 & 8,057 & 93 & $[0.0628,0.2135]$ & 12/1,614 & 12/1,614 & 0.0914\\
    Nelder--Mead + repair & 9,002 & 51 & 8,729 & 222 & $[0.1125,0.3523]$ & 51/2,127 & 51/2,127 & 0.1463\\
    \midrule
    All methods & 25,715 & 1,238 & 24,052 & 425 & $[0.0737,0.2120]$ & 349/5,266 & 69/4,843 & 0.1105\\
    \bottomrule
  \end{tabular*}
\end{table}

How do these errors affect the required penalty?  We study the
iterative biobjective method on 40 two-unit instances.  A \emph{run}
comprises all \emph{calls} for one instance.  Each call samples one
QUBO 100 times.  In $\eta\bar P_{\mathrm{tech}}+\bar C$, the cost
$\bar C$ includes the demand penalty at a fixed weight
(\cref{sec:study-methods}).  Dynamic programming gives the cost
profile $g$ and the critical weight
\[
  g(v)=\min\{\bar C(z):\bar P_{\mathrm{tech}}(z)=v\},\qquad
  \eta_{\mathrm{crit}}(\varepsilon)=
  \max_{v>0}\frac{g(0)-g(v)+\varepsilon}{v}.
\]
All $\varepsilon$-optimal responses are technically feasible exactly
when $\eta>\eta_{\mathrm{crit}}(\varepsilon)$ (\cref{prop:inexact-threshold}).

The QPU search uses the capped ordinary breakpoint update
(\cref{alg:sampled-phase}).  Its initial \emph{peak-demand estimate}
of $g(0)$ is the penalized cost of repeating the peak dispatch
throughout the horizon (\cref{sec:study-methods}).
\Cref{tab:exact-replays} in \cref{app:reference-accuracy} compares
ordinary and extrapolated updates for three references under exact solves.

The exact threshold $\eta_{\mathrm{crit}}(0)$ ranged from $1{,}250$
to $12{,}500$.  All 40 final weights exceeded it by a median factor
of $166.93$, but only 16 exceeded $\eta_{\mathrm{crit}}(e_k)$.
On 17 further instances, all lowest-energy raw samples were technically
feasible despite a violating state within tolerance.  On the remaining
seven, every such sample violated a technical constraint.
Of the 33 final calls with technically feasible lowest-energy samples,
only nine yielded one that also met demand.

Even a small fraction of $S_k$ can exceed the energy gap between the
best technically feasible and infeasible states.  Across 463 calls,
the median normalized error was $0.0782\%$, yet the median ratio
$\eta_{\mathrm{crit}}(e_k)/\eta_{\mathrm{crit}}(0)$ was $699.17$.
This ratio holds $e_k$ fixed.  Changing the penalty can change the
error, so the ratio gives no direct update rule.

Could errors observed on other fleets guide calibration?  To use
\cref{sec:inexact-calibration}, we would need to bound the error in
advance.  At each horizon, we held out each fleet in turn and fitted
three estimates $\hat\varepsilon_k$ on the other four
(\cref{app:oracle-study}).  An estimate covers a call if it bounds
the observed error and a run if it covers every call.  To certify
technical feasibility, it must also fall strictly below the energy
gap to the best technically infeasible state,
\[
  e_k\leq\hat\varepsilon_k<\min_{v>0}\{g(v)+\eta_k v\}-g(0).
\]
In 180 calls, this gap was nonpositive.  In another 267, it was positive
but no larger than $e_k$.  Even with the exact error, only 16 of 463
calls allowed certification, all of them final calls.

\begin{table}[!htbp]
  \centering
  \caption{Error estimates on held-out two-unit fleets.  We check
  both inequalities retrospectively in the last column, restricted
  to the 16 calls with observed error below the energy gap.}
  \label{tab:held-out-errors}
  \small
  \begin{tabular*}{\linewidth}{@{\extracolsep{\fill}}lrrr@{}}
    \toprule
    Estimate & Calls covered & Complete runs covered & Technical feasibility certified\\
    \midrule
    Constant & 436/463 & 32/40 & 2/16\\
    Proportional to $S_k$ & 433/463 & 32/40 & 2/16\\
    Affine in $\eta_k$ & 416/463 & 27/40 & 0/16\\
    \bottomrule
  \end{tabular*}
\end{table}

All three estimates covered the observed error in each of these
16 calls (\cref{tab:held-out-errors}).  The constant and proportional
estimates each covered 32 of 40 runs, yet each ruled out violations
in only two of the 16 calls.  The affine estimate ruled out none,
and only four of 40 fits met $c<\delta=1$ for extrapolation
(\cref{prop:inexact-search} in \cref{app:inexact-search}).
Thus estimates that cover most errors can be too conservative to
guide the choice of penalty.

\FloatBarrier

\section{Conclusion}
\label{sec:conclusion}

We have shown how to calibrate multiple QUBO penalty factors by
interpreting penalty calibration as a lexicographic optimization
problem.  For real-valued QUBO criteria, our sequential calibration
algorithm preserves a prescribed priority order under arbitrary tie
breaking with a polynomial number of exact weighted-sum solves,
independent of the coefficient values.  For inexact solves, we
establish a necessary and sufficient condition for preserving the
higher-priority optimum under a given additive error tolerance and
bound the resulting loss in the lower-priority objective.  Building
on this framework, we develop iterative biobjective and multiobjective
calibration methods as well as a modified Nelder--Mead algorithm that
exploits lexicographic comparisons to jointly optimize multiple penalty
factors without requiring prior knowledge of an optimal solution.

Our computational study on 185 multiperiod unit commitment instances
using a D-Wave Advantage quantum annealer yields five main findings.

\begin{itemize}[leftmargin=*,topsep=4pt,itemsep=4pt]
  \item \textbf{Feasibility and solution quality favor different
  calibration strategies.}
  Iterative biobjective calibration with repair and modified
  Nelder--Mead with repair achieve the highest feasibility rates
  among the QPU-based methods, each finding feasible schedules on
  182 of 185 instances.  Biobjective calibration reaches $95\%$
  coverage after four QPU calls, compared with eleven for
  Nelder--Mead.  However, Nelder--Mead returns the cheaper schedule
  on 144 of the 180 instances for which both methods find feasible schedules.

  \item \textbf{Classical repair is essential to the observed performance.}
  Across more than 3.2 million QPU reads, repair increases the
  proportion of feasible solutions from $0.06\%$ to $29.15\%$.
  Retaining repaired solutions from earlier iterations further
  improves feasibility and operating costs without requiring additional
  QPU calls.  The randomized classical baseline with repair achieves
  feasibility on 184 instances, highlighting the substantial contribution
  of classical processing to the overall results.

  \item \textbf{Sufficient penalty factors do not guarantee feasible samples.}
  On all 40 two-unit instances, the final biobjective penalty factor
  exceeds the theoretical threshold for technical feasibility under
  exact solves.  Nevertheless, on seven instances, even the lowest-energy
  samples violate technical constraints.  These results demonstrate
  that an observed constraint violation alone provides insufficient
  evidence for increasing the corresponding penalty factor.

  \item \textbf{Incorporating solver errors requires sufficiently accurate
  error bounds.}
  Accounting for the observed sampling error reduces the number of
  two-unit instances with guaranteed technical feasibility from 40
  to 16.  Although error estimates derived from other fleets cover
  most observed errors, they are generally too conservative to certify
  feasibility.  Obtaining reliable and sufficiently tight error bounds
  therefore remains a central challenge for applying the theoretical
  guarantees in practice.

  \item \textbf{Classical optimization remains substantially more efficient.}
  Gurobi solves the MILP formulation faster on every instance, even
  when excluding embedding and communication overhead from the quantum
  annealing experiments.  Its median solution time of $0.010\,\mathrm{s}$
  is more than two orders of magnitude below those of biobjective
  calibration ($1.30\,\mathrm{s}$) and Nelder--Mead ($4.38\,\mathrm{s}$).
  The corresponding median operating cost gaps relative to the MILP
  reference are $44.76\%$ and $31.01\%$, respectively.  Thus, considerable
  improvements in both computational efficiency and solution quality
  are required for quantum annealing to become competitive on the
  instances studied here.
\end{itemize}

A promising future research direction is to integrate the estimation of solver errors
directly into the calibration process.  In particular, adapting the
sampling budget to the current penalty vector could help determine
whether additional samples or an adjustment of the penalty factors is
more likely to improve the solution.  Such an approach could exploit
the relationship between penalty factors and solver accuracy
established in this paper.

A second direction is to combine multiobjective penalty calibration
with online learning.  A model could learn the relationship between
demand, feasibility, and operating costs from solutions sampled during
the optimization process.  The calibration procedure could simultaneously
adapt the model's hyperparameters, allowing demand information to guide
the search implicitly while retaining the original balance equations
as an explicit feasibility criterion.

\paragraph*{Acknowledgments}
We acknowledge funding from the Bundesministerium für Wirtschaft
und Energie (Germany) through the project \enquote{EnerQuant} (Grant
No.~03EI1025A).  We thank the Jülich Supercomputing Centre
(\url{https://www.fzjuelich.de/ias/jsc}) for providing computing
time on the D-Wave Advantage™ System JUPSI through
the Jülich UNified Infrastructure for Quantum computing (JUNIQ)
project \enquote{Robust optimization for the Unit Commitment Problem}
(Project No.~28042).

\paragraph*{Acknowledgment of AI Use}
In the preparation of this work, the authors used GPT-6.1 Sol and GPT-6.1--GPT-6.3 Astra to revise and improve the performance of the classical outer loop
and to prepare tables and figures for the computational study.  AI tools also
assisted with literature searches, the comparison of related methods,
the presentation of the proofs, and language editing.
While AI assistance was used under continuous human oversight, the research ideas, design,
and evaluation were author-driven.  The authors reviewed and edited all AI-generated
output and take full responsibility for the final work.


\printbibliography

\clearpage
\appendix
\section{Additional Theoretical Results}
\label{app:theory}

\subsection{Objective Gaps and Mixed-Radix Weights}
\label{app:mixed-radix}

Suppose distinct values of $f_j$ differ by at least $\gamma_j>0$
for $j<L$.  In \cref{prop:adaptive-lexicographic-scalarization},
we can take $\delta_1=\gamma_1$ and
\[
  \delta_\ell=\min\{\gamma_\ell,\alpha_\ell\delta_{\ell-1}-B_\ell\},
  \qquad 2\leq\ell<L.
\]
Among minimizers of $G_{\ell-1}$, the gap is determined by $f_\ell$,
giving the first bound.  For all other points, the proof of
\cref{prop:adaptive-lexicographic-scalarization} gives the second.
Range bounds also allow us to choose weights in advance.

\begin{corollary}[Mixed-radix weights]
\label{cor:mixed-radix-lexicographic}
Let $\Delta_j\geq\max_X f_j-\min_X f_j$ and set $\gamma_L=1$
for normalization.  The weights
\begin{equation}
  \lambda_L=1,\qquad
  \lambda_\ell=\frac{1}{\gamma_\ell}
    \prod_{h=\ell+1}^{L}\left(1+\frac{\Delta_h}{\gamma_h}\right),
    \quad \ell=1,\ldots,L-1,
    \label{eq:generic-mixed-radix-weights}
\end{equation}
preserve the lexicographic order of all images of $(f_1,\ldots,f_L)$.
For integral criteria one may set every $\gamma_j=1$.
\end{corollary}

\begin{proof}
At the first differing criterion $\ell$, the better image gains
at least $\lambda_\ell\gamma_\ell$ if $\ell<L$.  Since
$\lambda_h\Delta_h=\lambda_{h-1}\gamma_{h-1}-\lambda_h\gamma_h$ for $h>1$,
the remaining criteria can offset at most
$\sum_{h>\ell}\lambda_h\Delta_h=\lambda_\ell\gamma_\ell-1$.
If $\ell=L$, the positive weight $\lambda_L$ suffices.
\end{proof}

\subsection{Proof of the Coefficient-Independent Call Bound}
\label{app:binary-call-bound}

\begin{proof}[Proof of \cref{prop:binary-call-bound}]
For $d_k>0$, both updates increase $\lambda_k$ strictly and satisfy
$\lambda_{k+1}\geq(b^\star-b_k)/d_k$.  Thus the contraction in
\cref{prop:one-direction-dichotomic-search} holds with either update.
For $v\geq2$ initial calls with $s_k>0$, consider the positive
determinants $D_1,\ldots,D_{v-1}$ from that proof.  For $1\leq k\leq v-3$,
\[
  D_{k+2}\leq(d_{k+1}-d_{k+2})s_{k+1}
  \leq d_{k+1}s_{k+1}\leq\tfrac14 d_k s_k\leq\tfrac14 D_k,
\]
where the last inequality uses $d_k<d_{k-1}$ and $d_{k-1}s_k\leq D_k$.

Let $e_1$ be the first unit vector and set
$a=c_1-f_1^\star e_1$, $h=b^\star e_1-c_2$, and $u^{(k)}=\phi(x^{(k)})$.
Since $d_k=a^\top u^{(k)}$ and $b^\star-b_k=h^\top u^{(k)}$,
\[
 D_{k+1}=\sum_{1\leq i<j\leq r}
   (a_i h_j-a_j h_i)
   \bigl(u_i^{(k)}u_j^{(k+1)}-u_j^{(k)}u_i^{(k+1)}\bigr).
\]
Thus all determinants are values of one fixed linear form on
$\{-1,0,1\}^p$, $p=\binom r2$, even when the reference changes.

Apply the subset-sum argument attributed to Goemans by
\textcite{radzik1998fractional} \parencite[see also][Section~3.1]{dadush2023accelerated}
separately to the odd and even indices.  In each subsequence of length
$q$, every term exceeds the sum of all later terms by geometric decrease.
Distinct subsets therefore give distinct sums and hence distinct vector
sums in $\{-q,\ldots,q\}^p$.  Thus $2^q\leq(2q+1)^p$.
For $q\geq p$ this gives $q/p\leq\log_2(3p)+\log_2(q/p)$, so
$q=O(p\log(p+1))$ since $\log_2 u\leq u/2$ for $u\geq4$.
Counting both subsequences, the initial call, and at most two further
calls with $s_k=0$ gives $O(r^2\log r)$ calls.
\end{proof}

\subsection{Search with an Additive Error Bound}
\label{app:inexact-search}

Use the notation of \cref{sec:inexact-calibration} and assume that
each call at $\lambda_k$ returns a response with error at most
$\varepsilon_k=a+c\lambda_k$, where $a\geq0$ and $0\leq c<\delta$.
For $d_k=d(x^{(k)})>0$, the breakpoint in
\eqref{eq:one-direction-breakpoint} can now fall below $\lambda_k$.
Starting from $\lambda_0=1$, the multiplicative safeguard
$\lambda_{k+1}=\max\{\widehat\lambda_{k+1},\rho_{\mathrm{saf}}\lambda_k\}$ with
$\rho_{\mathrm{saf}}>1$ gives $\lambda_k\geq\rho_{\mathrm{saf}}^k$.  Hence $d_k=0$ once
$\rho_{\mathrm{saf}}^k>\Lambda_{a,c}$.  The safeguard needs no error estimate to run.
The following alternative uses $a$ and $c$ explicitly.

\begin{proposition}[Extrapolated update]
\label{prop:inexact-search}
Under the above error bound, start at $\lambda_0=1$.  At call $k$,
return $x^{(k)}$ if $d_k=0$.  Otherwise, for any current reference
$\mathrm{UB}_2\geq b^\star$, set
\[
  B_k=\mathrm{UB}_2-E_{\lambda_k}(x^{(k)})+2\varepsilon_k,\qquad
  \lambda_{k+1}=
  \begin{cases}
     \lambda_k+2B_k/(d_k-c), & B_k>0,\\
     \lfloor\lambda_k\rfloor+1, & B_k=0.
  \end{cases}
\]
Successive responses with positive primary gap satisfy
$d_{k+1}-c\leq(d_k-c)/2$.  The search reaches $d_k=0$ in finitely
many calls, and in $O(r\log r)$ calls under the binary representation
of \cref{prop:binary-call-bound}.
\end{proposition}
\begin{proof}
Since $E_{\lambda_k}(x^{(k)})\leq b^\star+\varepsilon_k$,
$B_k\geq\varepsilon_k$.  If $B_k=0$, then $a=c=0$ and we have the
exact tie of \cref{prop:one-direction-dichotomic-search}, so the next
response has $d_{k+1}=0$.  Otherwise put $\Delta\lambda_k=\lambda_{k+1}-\lambda_k>0$.
At the old weight the next response has value at least
$m_{\lambda_k}\geq E_{\lambda_k}(x^{(k)})-\varepsilon_k$.
At the new weight its error is at most $\varepsilon_k+c\Delta\lambda_k$.  Hence
\[
  E_{\lambda_k}(x^{(k)})-\varepsilon_k+\Delta\lambda_k\,d_{k+1}
  \leq E_{\lambda_{k+1}}(x^{(k+1)})
  \leq b^\star+\varepsilon_k+c\Delta\lambda_k .
\]
Thus $\Delta\lambda_k(d_{k+1}-c)\leq B_k$, proving the contraction.  Every positive
$d_k$ has $d_k-c\geq\delta-c>0$, proving termination.

If $v$ calls have $d_k>0$, each of the $v$ values $d_k-c$ exceeds
the sum of all later ones by geometric decrease.  They are linear in
the same binary coordinates, including the constant.  As in
\cref{app:binary-call-bound}, their $2^v$ distinct subset sums require
distinct vector sums in $\{0,\ldots,v\}^r$.  Hence $2^v\leq(v+1)^r$
and $v+1=O(r\log r)$.
\end{proof}

For $a=c=0$ and $B_k>0$, this gives
$2\widehat\lambda_{k+1}-\lambda_k$, the extrapolation tested by
\textcite{dadush2023accelerated} in their look-ahead step.  We accept
it unconditionally because the search may cross the critical weight.
For example, the images $(d,f_2)=(0,0),(1,-2)$ with $\mathrm{UB}_2=0$
give a critical weight of two but an extrapolated weight of three.

\subsection{Preserving Priorities across Stages}
\label{app:inexact-transfer}

For the construction in \cref{prop:adaptive-lexicographic-scalarization},
assume that the preceding aggregate and its minimizer are known exactly.
The proof gives a gap of at least $\alpha_\ell\delta_{\ell-1}-B_\ell$
to every point that fails to minimize $G_{\ell-1}$.  Hence
$\alpha_\ell\delta_{\ell-1}>B_\ell+\varepsilon_\ell$ preserves the
earlier priorities in every $\varepsilon_\ell$-optimal response at
stage $\ell$.

In the iterative construction, a response with $d=0$ can occur below
$\lambda_{\mathrm{crit}}$.  For the two images above, $\lambda=1$ and
$\varepsilon=1$ admit $(0,0)$, yet rounding up to two leaves both
images tied.  Generally, attaining $d=0$ within tolerance $\varepsilon$
implies $m_\lambda\geq b^\star-\varepsilon$.  For $\alpha>\lambda$ and
$x\in X_+$ this gives
\[
  E_\alpha(x)-b^\star
  =E_\lambda(x)-b^\star+(\alpha-\lambda)d(x)
  \geq(\alpha-\lambda)\delta-\varepsilon.
\]
Thus $\alpha=\lfloor\lambda+\varepsilon/\delta\rfloor+1$ suffices for
all exact minimizers at $\alpha$ to minimize $f_1$.  For a tolerance
$\varepsilon'$ at $\alpha$, it suffices that
$(\alpha-\lambda)\delta>\varepsilon+\varepsilon'$.
Under the affine bound with $c<\delta$, this condition becomes
$\alpha>\lambda+2\varepsilon_\lambda/(\delta-c)$.
Using the returned secondary value as the next exact minimum in
\cref{cor:one-direction-multicriteria} also requires secondary
optimality, which follows from $\varepsilon<\gamma$ when $d=0$
by \cref{prop:inexact-threshold}(iii).

\clearpage
\section{Experimental Setup and Evaluation Procedures}
\label{app:experimental-setup}

\subsection{Instance Generation}
\label{sec:study-instances}

Our demand data originate from PGLib-UC, version~19.08
\parencite{pglibuc2019,knueven2020uc}.  The initial data import omitted
renewable generation, interpreted load as residual demand, and reduced
repeated 48-period profiles to one 24-period cycle.  It represented
category-dependent start-up costs by their maximum and piecewise-linear
production costs by the average cost at maximum output.  To avoid
incompatible unit attributes and extreme cost coefficients in some
records, we paired one of these demand profiles with a catalog of
20 thermal units designed to vary output limits, minimum times, and
the trade-off between start-up and variable costs.  We set exogenous
supply to zero.

For each $I=2,4,\ldots,12$, we generated 20 candidate fleets by sampling
$I$ units without replacement and kept each fleet fixed across horizons
$T=3,6,\ldots,24$.  Integrating a periodic cubic spline through the
demand profile over $T$ equal intervals preserved total demand before
scaling.  We scaled and rounded demand to target a peak load of $70\%$
of installed capacity.  The resulting ratios
$\max_t rd_t/\sum_i maxgen_i$ range from $0.667$ to $0.722$.
We capped minimum up- and down-times at two periods.

To screen the fleets, we considered 100 auxiliary demand scenarios
per fleet and horizon.  For each scenario, we solved a MILP that
allowed excess generation.
We weighted each horizon's total excess generation by $2^{-T/3}$ and
selected the five fleets per unit count with the lowest weighted sums
across horizons, breaking ties at random.
Of the 48 combinations of $I$ and $T$, we retained the 37 for which
we found QPU embeddings for all five fleets
(\cref{tab:retained-instance-grid}).

\begin{table}[!hb]
    \centering
    \caption{Retained instance grid.  Every retained $(I,T)$ size class
    contains five fleet variants.}
    \label{tab:retained-instance-grid}
    \begin{tabular}{@{}clrr@{}}
        \toprule
        Units $I$ & Retained period counts $T$ & Size classes & Instances \\
        \midrule
        $2,4,6$ & $3,6,9,12,15,18,21,24$ & 24 & 120 \\
        $8$     & $3,6,9,12,15,18$        &  6 &  30 \\
        $10$    & $3,6,9,12$              &  4 &  20 \\
        $12$    & $3,6,9$                 &  3 &  15 \\
        \midrule
        Total   &                          & 37 & 185 \\
        \bottomrule
    \end{tabular}
\end{table}

With generation step $\Delta=1$, the logarithmic encoding in
\cref{sec:ucp-formulations} uses 24 to 738 logical bits.  Demands and
generation limits are integral.  For any MILP-feasible commitment,
\cref{prop:ucp-repair} gives an encoded dispatch that meets demand at
minimum continuous cost.  Conversely, every fully feasible binary state
gives a feasible MILP schedule.  The two constrained models therefore
have the same optimal cost on all 185 instances.
The companion repository
\url{https://github.com/GrafFenryl/EnerQuant-Penalty-Factor-Optimization/}
provides the instances in JSON format and code for loading them and
evaluating solutions.

\subsection{Method Implementations}
\label{sec:penalty-implementation}
\label{sec:study-methods}

\Cref{tab:method-hyperparameters} gives the numerical settings for the
methods of \cref{sec:penalty-calibration-methods} and the benchmarks.
In a method name, \emph{repair} refers to feedback during calibration.
Based on preliminary experiments, we use repair in both iterative
methods on all instances.  For Nelder--Mead, we compare raw and repaired
feedback.  We assess post hoc repair separately in
\cref{sec:repair-comparison}.

\begin{itemize}[leftmargin=*]
  \item \textbf{Fixed multiobjective method (\texttt{fix\_multiobj}).}
  The five criteria in \eqref{eq:penta-merit} give five calls without
  repair during calibration.  In \eqref{eq:sampled-fixed-recursion},
  only $P_c+P_d$ receives an offset $o_3$
  (\cref{tab:method-hyperparameters}).

  \item \textbf{Iterative biobjective method with repair
  (\texttt{it\_biobj\_repair}).}
  We use $(A,B)=(\bar P_{\mathrm{tech}},\bar C)$ in
  \cref{alg:sampled-phase}, with
  \[
    \begin{aligned}
      \bar P_{\mathrm{tech}} &= \chi(P_b+P_e)+P_c+P_d,
      &\chi &= \max_{i\in\mathcal I}\max\{minup_i,mindown_i\},\\
      \bar C &= C_{\mathrm{UCP}}+\lambda_aP_a,
      &\lambda_a &= \left\lceil 2TI\left(\max_i startcost_i+
                                      \max_i varcost_i\right)\right\rceil.
    \end{aligned}
  \]
  The multiplier $\eta$ gives
  $(\lambda_b,\lambda_{c+d},\lambda_e)=(\chi\eta,\eta,\chi\eta)$,
  while $\lambda_a$ remains fixed.  Since $\chi\geq\max_i mindown_i$,
  $\bar P_{\mathrm{tech}}$ is a nonnegative integer
  (\cref{sec:ucp-formulations}).  The all-off state attains
  $v_A^{\mathrm{ref}}=0$, so every positive gap is at least one.
  A tolerance $\varepsilon$ therefore raises the critical weight by
  at most $\varepsilon$ (\cref{prop:inexact-threshold}).  This guarantee
  concerns technical feasibility alone, since demand balance enters $\bar C$.

  We initialize $v_B^{\mathrm{ref}}$ with the \emph{peak-demand estimate}.
  We dispatch units in merit order up to peak demand and hold their
  output constant.  The estimate includes generation costs, one start
  per producing unit, and the demand penalty.  Although this dispatch
  is infeasible, its penalized cost is a guaranteed upper bound on
  $g(0)$ for all 185 instances (\cref{app:reference-accuracy}).
  During calibration we apply only consistency repair
  (\cref{sec:ucp-repair}).

  \item \textbf{Iterative multiobjective method with repair
  (\texttt{it\_multiobj\_repair}).}
  We start with $P_e$ and introduce $P_b$, $P_c+P_d$, $P_a$, and
  $C_{\mathrm{UCP}}$ in that order.  Each of the four phases uses
  full repair to update its reference.

  \item \textbf{Nelder--Mead method (\texttt{nelder\_mead}).}
  We use the raw representative to evaluate \eqref{eq:penta-merit}.
  Following \textcite{halffmann2023}, we scale the initial penalties
  with the costs, generation limits, and minimum times.  For all three
  Nelder--Mead variants and the fixed-penalty baseline, we set
  \begin{equation}
    \begin{aligned}
      \lambda_a^0 &= \max_i varcost_i, \qquad
      \lambda_{c+d}^0 = \lambda_a^0\max_i maxgen_i,\\
      \lambda_b^0 &= \max_i startcost_i
        +\lambda_{c+d}^0\max_i\{minup_i,mindown_i\},\\
      \lambda_e^0 &= \max_i mingen_i+\lambda_b^0+\lambda_{c+d}^0.
    \end{aligned}
    \label{eq:initialpenaltyfactors}
  \end{equation}
  The initial simplex perturbs the factors in the order $a,b,c+d,e$
  and evaluates the unperturbed vector last.


  \item \textbf{Nelder--Mead method with repair
  (\texttt{nelder\_mead\_repair}).}
  We apply full repair to all candidates before selecting the
  representative for each vertex.  The initial simplex and all
  other settings agree with \texttt{nelder\_mead}.

  \item \textbf{Fixed penalties (\texttt{fixed\_penalties}).}
  For each instance, we apply the factors in \cref{eq:initialpenaltyfactors}
  once.  The fifth evaluation of the raw-state-guided Nelder--Mead run sampled
  exactly this vector on the QPU.  Its 100 reads form the entire candidate
  pool for this baseline.  We apply the same post hoc repair and state
  selection as for the other methods.

  \item \textbf{Randomized Nelder--Mead method with repair
  (\texttt{nelder\_mead\_random\_repair}).}
  This classical baseline replaces the QPU in \texttt{nelder\_mead\_repair}
  with a random generator of commitment patterns.  Let $\bar\lambda_k$
  be the mean of the four penalty factors at call $k$, starting at
  $k=1$ with $\bar\lambda_1>0$.  The ratio of the current mean to its
  running average determines the target fraction $\pi_k$ of active
  commitment bits.  With $N_{\mathrm{on}}=TI$, we set
  \begin{equation}
    \pi_k=0.7\,\frac{k\,\bar\lambda_k}{\sum_{j=1}^k\bar\lambda_j},
    \qquad
    n_{\mathrm{on},k}=\max\bigl\{1,\min\{\lfloor \pi_k N_{\mathrm{on}}\rfloor,
                                 N_{\mathrm{on}}-1\}\bigr\}.
    \label{eq:random-active-count}
  \end{equation}
  For each of 100 states per call, we select $n_{\mathrm{on},k}$ commitment bits
  uniformly without replacement, set them to one, and set all other
  bits to zero.  We apply full repair to each state and use the one
  with the lowest weighted energy to evaluate the vertex.

  \item \textbf{MILP reference (\texttt{gurobi}).}
  Gurobi solves the original UCP MILP with objective $C_{\mathrm{UCP}}$ and
  explicit feasibility constraints.
\end{itemize}

\begin{table}[!htbp]
\centering
\caption{Parameter settings used in the computational study.
The stagnation test uses a window of $W$ iterations and threshold $\xi$.}
\label{tab:method-hyperparameters}
\scriptsize
\begin{tabularx}{\linewidth}{@{}p{0.27\linewidth}Y@{}}
\toprule
Method & Parameter settings \\
\midrule
\texttt{fix\_multiobj}
& The offset for $P_c+P_d$ is $o_3=T\sum_i (mindown_i-1)/mindown_i$.\\
\addlinespace
\texttt{it\_biobj\_repair}
& Initial weight $\eta_0=1$, fallback factor $\beta=2$, cap $\kappa=100$,
  iteration limit $K=20$, $W=10$, and $\xi=1$.\\
\addlinespace
\texttt{it\_multiobj\_repair}
& One initial call for $P_e$, then the same settings as
  \texttt{it\_biobj\_repair} in each phase.\\
\addlinespace
\texttt{nelder\_mead}
& Root perturbation $q=0.1$, $(\alpha,\gamma_{\mathrm{NM}},\rho,\sigma)=(1.75,3,0.005,0.9)$,
  iteration limit $K=20$, $W=10$, $\xi=1$, and dispersion threshold
  $\tau_{\mathrm{NM}}=(\lambda_a^0\lambda_b^0\lambda_{c+d}^0\lambda_e^0)^{1/8}$ using the
  initial factors in \eqref{eq:initialpenaltyfactors}.\\
\addlinespace
\texttt{nelder\_mead\_repair}
& Same as \texttt{nelder\_mead}.\\
\addlinespace
\texttt{nelder\_mead\_random\_repair}
& Initial target fraction $0.7$.  Other settings match those of \texttt{nelder\_mead}.\\
\addlinespace
\texttt{gurobi}
& Time limit $300\,\mathrm{s}$, relative MIP-gap tolerance $10^{-4}$, and default settings otherwise. \\
\bottomrule
\end{tabularx}
\end{table}

\subsection{Computational Environment}
\label{app:study-environment}

We timed the classical computations on an Intel Core i7-1370P
(1.90~GHz) with 32~GB of RAM and 64-bit Windows 11 Enterprise.
We used Python~3.13 and Gurobi~11.0.2 for the MILP reference solves,
and Python~3.13.15 and NumPy~2.3.5 for the subsequent analysis.

We accessed D-Wave's \texttt{Advantage\_system5.4} through the
\texttt{jsc\_europe} profile.  Its Pegasus $P_{16}$ topology
\parencite{boothby2020pegasus} has 5760 nominal qubits, of which
5614 were active, with 40050 couplers.  The programmable ranges were
$h\in[-4,4]$ and $J\in[-1,1]$, with extended range $[-2,1]$ for $J$.
We used the default $20\,\mu\mathrm{s}$ forward anneal and default
settings for chain strength, coefficient scaling, and thermalization.

We submitted QUBOs through Ocean SDK~7.0.0 using
\texttt{DWaveSampler} from \texttt{dwave-system}~1.25.0.
We used \texttt{dwave-cloud-client}~0.12.0 for communication,
\texttt{dimod}~0.12.16 for binary quadratic models and sample sets,
and \texttt{dwave-networkx}~0.8.15 for hardware graphs.
For the embedding search, we used \texttt{EmbeddingComposite} with
\texttt{minorminer}~0.2.14.  We reused compatible embeddings and
resolved broken chains by the default majority vote.  All other
parameters retained their defaults.

Both iterative methods and both QPU-based Nelder--Mead variants used
100 reads per call.  The fixed multiobjective method used $1{,}000$
reads per call on 147 instances and 100 on the remaining 38.
Call counts alone therefore give an incomplete measure of sampling
effort (\cref{tab:method-call-counts}).  During the experiments, we
recorded the weights, raw logical samples, occurrence counts, energies,
and QPU access time of each call for subsequent analysis.

\subsection{Evaluation Metrics}
\label{sec:study-metrics}

\paragraph{Schedule selection.}
For call $k$, set $\lambda_{c,k}=\lambda_{d,k}=\lambda_{c+d,k}$.
In the priority order of \eqref{eq:penta-merit}, the weights and
the resulting objective are
\[
  \begin{aligned}
    (w_{1,k},\ldots,w_{5,k})&=
       (\lambda_{e,k},\lambda_{b,k},\lambda_{c+d,k},\lambda_{a,k},w_{C,k}),\\
    Q_k(z)&=w_{C,k} C_{\mathrm{UCP}}(z)
           +\sum_{j\in\{a,b,c,d,e\}}\lambda_{j,k}P_j(z),
  \end{aligned}
\]
where $w_{C,k}$ is zero until cost is activated and one thereafter.
A call is eligible if all five penalty weights and $w_{C,k}$ are
present, finite, and strictly positive.  The representatives in
\eqref{eq:sampled-representatives} guide calibration.  For reporting,
we use every sample from the calls indicated below.  In the repaired
cases, we apply full repair to each sample before selection.

\smallskip
{\small
\begin{tabular*}{\linewidth}{@{\extracolsep{\fill}}lll@{}}
  \toprule
  Selection & Calls included & Samples ranked \\
  \midrule
  \emph{Overall best--original}  & All eligible calls & Original samples \\
  \emph{Overall best--repaired}  & All eligible calls & Fully repaired samples \\
  \emph{Last iteration--original} & Last eligible call only & Original samples \\
  \emph{Last iteration--repaired} & Last eligible call only & Fully repaired samples \\
  \bottomrule
\end{tabular*}\par}
\smallskip

Our main comparison uses \emph{Overall best--repaired}.  Since weights
vary across calls, we use the unweighted violation scores
\begin{equation}
  V_{\mathrm{tech}}(z)=P_b(z)+P_c(z)+P_d(z)+P_e(z),\qquad
  V_{\mathrm{dem}}(z)=P_a(z).
  \label{eq:evaluation-violations}
\end{equation}
For method $h$ and instance $i$, we select $z_{h,i}$ by minimizing
$(V_{\mathrm{tech}},V_{\mathrm{dem}},C_{\mathrm{UCP}})$ lexicographically.
After repair, this \emph{technical--demand--objective} (TDO) ordering
selects a least-cost feasible schedule whenever one exists, since
$P_b=P_e=0$ and $P_c,P_d\geq0$.  In 11 raw TDO selections from the
last eligible call, negative $P_d$ masked technical violations despite
$V_{\mathrm{tech}}=V_{\mathrm{dem}}=0$.  Four of these calls contained
a feasible alternative.  Screening all samples in
\cref{sec:repair-comparison} thus yields 62 feasible pairs instead of 58.

\paragraph{Feasibility and cost.}
We report technical, demand, and full feasibility rates over 185
instances.  For Gurobi's MILP reference cost $C_i^{\mathrm{ref}}>0$,
the absolute relative deviation is
\begin{equation}
  G_{h,i}
    =\left|\frac{C_{\mathrm{UCP}}(z_{h,i})}{C_i^{\mathrm{ref}}}-1\right|.
  \label{eq:objective-deviation}
\end{equation}
We report the median of $100G_{h,i}$ over fully feasible schedules
and the number of contributing instances.  Infeasible schedules can
cost less than the reference (\cref{sec:method-comparison}).

\paragraph{Computational effort.}
We report median CPU plus QPU time and quartiles over all 185
instances, including failures.  We sum D-Wave's
\texttt{qpu\_access\_time} values and count postprocessing, including
repair and selection, once in CPU time.  The randomized baseline runs
entirely on the CPU.  We exclude data loading, sampler initialization,
embedding, communication (\cref{app:hardware-overhead}), and error analysis.
We report physical qubit counts and \texttt{minorminer} times for each
full graph, whose embedding also covers subgraphs from zero weights
or cancellations.

\subsection{Accuracy of Weighted-Sum Solves}
\label{app:oracle-study}

\paragraph{Exact minima and bounds.}
For call $k$ we evaluate $Q_k$ at the recorded weights, treated as
exact binary rationals.  We include the $2{,}661$ calls with inactive
criteria and count the call reused for fixed penalties only once.
For the lowest-energy raw sample $z^{(k)}$ and bounds
$L_k\leq\min_z Q_k(z)\leq U_k$,
\[
  Q_k(z^{(k)})-U_k
  \leq e_k\coloneqq Q_k(z^{(k)})-\min_z Q_k(z)
  \leq Q_k(z^{(k)})-L_k.
\]
We set both bounds to the minimum when known.  A zero upper bound
on $e_k$ proves a hit, a positive lower bound proves a miss, and
all other calls remain unresolved.

For $U_k$ we minimize $Q_k$ over the all-off state, the fully repaired
samples of call $k$, and all raw samples from all searches on that
instance, including later calls.  For $L_k$ we minimize weighted
variable cost plus demand penalty per period over all encoded outputs,
including offline generation.  We omit start-up costs and subtract
$\max\{0,\lambda_{d,k}|W_t(mindown_i)|-\lambda_{b,k}\}$ per possible
missed start at $t\geq2$ to allow for negative $P_d$
(\cref{sec:ucp-formulations}).

For two units, backward dynamic programming gives the exact minimum.
With minimum times capped at two periods, we retain two adjacent
commitments and enumerate preceding commitments, starts, and output bits.
For the biobjective QUBO $\eta_k\bar P_{\mathrm{tech}}+\bar C$
(\cref{sec:study-methods}), we also track the accumulated technical
penalty to obtain $g(v)=\min\{\bar C(z):\bar P_{\mathrm{tech}}(z)=v\}$.
For the call bounds in \cref{sec:study-budget}, we compute ranges over
all binary states using dispatch extrema and unrestricted starts for
$P_a$, $C_{\mathrm{UCP}}$, and $\bar C$, and per-unit enumeration for
$P_b$ and $P_c+P_d$.

\paragraph{Normalized errors.}
Let $S_k$ be the sum of the absolute nonconstant coefficients of $Q_k$
after collecting like terms.  For $S_k>0$, $e_k/S_k$ is invariant under
constant shifts and positive rescaling.  For proven misses we divide
both error bounds by $S_k$ and take the median of each endpoint.
The resulting interval contains the median of $e_k/S_k$ (\cref{tab:archive-checks}).
We round the bounds outward and pool calls for the last row.

For coefficient vectors $q_1,q_2$ of $\bar P_{\mathrm{tech}},\bar C$
in the same nonconstant monomial basis, a uniform normalized tolerance
implies an affine bound as in \cref{sec:inexact-calibration},
\[
  \frac{e_k}{S_k}\leq\tau_{\mathrm{err}}
  \quad\Longrightarrow\quad
  e_k\leq\tau_{\mathrm{err}}\|\eta_k q_1+q_2\|_1
  \leq\underbrace{\tau_{\mathrm{err}}\|q_2\|_1}_{a}
      +\underbrace{\tau_{\mathrm{err}}\|q_1\|_1}_{c}\eta_k.
\]

\paragraph{Error estimates on held-out fleets.}
For each two-unit fleet, we train on all biobjective calls from the
other four fleets at the same horizon.  We use the largest training
error as the constant tolerance and the largest training value of
$e_k/S_k$ times the test call's $S_k$ as the proportional tolerance.
For the separately fitted $a+c\eta_k$, we set $a$ to the largest
first-call error and $c$ to the least nonnegative slope covering all
training calls (\cref{sec:empirical-calibration}).

\FloatBarrier
\section{Additional Computational Results}
\label{app:additional-results}
\subsection{Embedding and Communication Overhead}
\label{app:hardware-overhead}
\label{sec:embedding-results}
\label{sec:communication-overhead}

\begin{figure}[!htbp]
  \centering
  \begin{subfigure}[t]{0.49\linewidth}
    \centering
    \includegraphics[width=\linewidth]{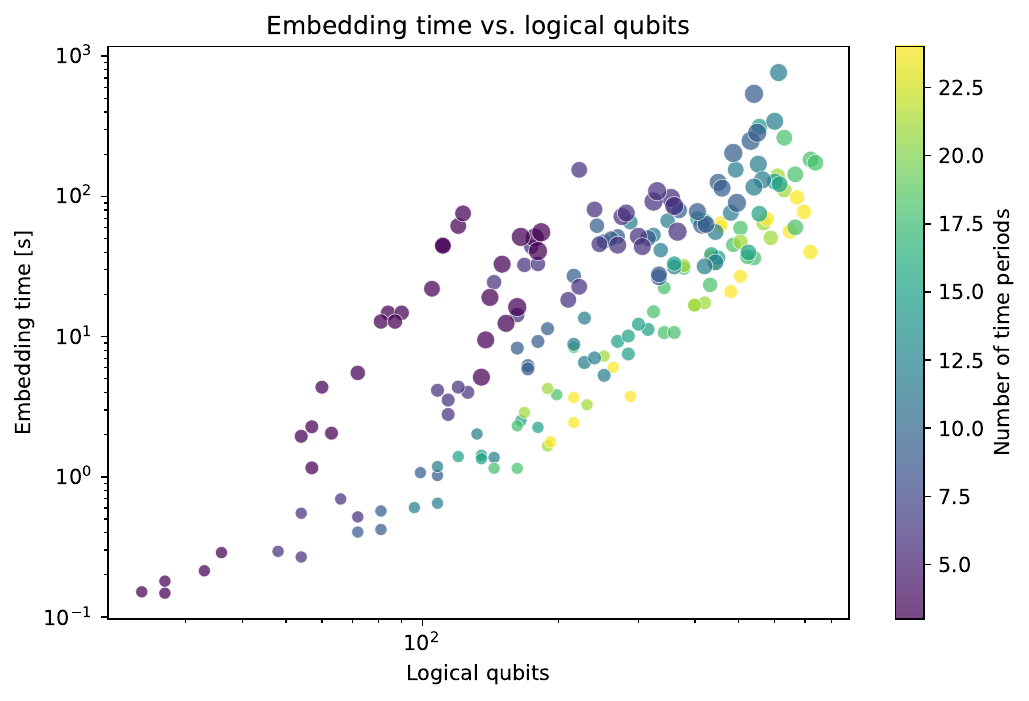}
    \caption{Embedding time.}
  \end{subfigure}\hfill
  \begin{subfigure}[t]{0.49\linewidth}
    \centering
    \includegraphics[width=\linewidth]{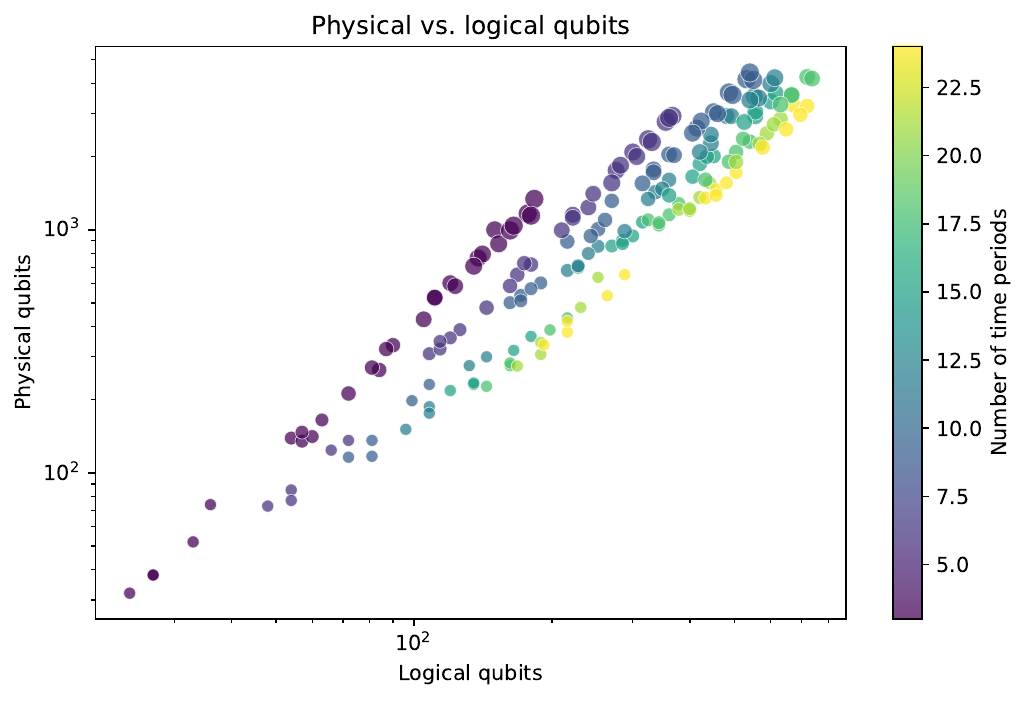}
    \caption{Physical-qubit use.}
  \end{subfigure}
  \caption{One embedding per instance on logarithmic axes.
  Color indicates the number of periods, and marker area indicates fleet size.}
  \label{fig:embedding-scaling}
\end{figure}

\paragraph{Embedding.}
The 24 to 738 logical variables required 32 to 4430 physical qubits
(\cref{fig:embedding-scaling}).  Physical-qubit use and embedding
time both increased with logical size (Spearman correlations $0.936$ and
$0.784$, respectively).  The median ratio of physical to logical
qubits rose from 2.24 in the smallest size quartile to 5.28 in the
largest.

Embedding time ranged from $0.148$ to $765.67\,\mathrm{s}$ with a
median of $27.84\,\mathrm{s}$.  The longest time occurred at 612
variables.  Up to 144 variables, the medians were 222.5 qubits and
$1.69\,\mathrm{s}$, compared with 2952.5 qubits and $83.84\,\mathrm{s}$
in the largest quartile (441--738 variables).

\newpage
\paragraph{Communication overhead.}
For each method $h$ and instance $i$, we subtract reported QPU access
time from client sampling time and divide by the number of calls.
Let $\mathcal H_i^+$ be the set of methods with positive differences.
When this set is nonempty, we estimate the overhead per call and
the total overhead per run by
\begin{equation}
  \widehat c_i
    =\frac{1}{|\mathcal H_i^+|}
      \sum_{h\in\mathcal H_i^+}
      \frac{T^{\mathrm{sample}}_{h,i}-T^{\mathrm{QPU}}_{h,i}}
           {N^{\mathrm{eval}}_{h,i}},
  \qquad
  \widehat T^{\mathrm{comm}}_{h,i}
    =N^{\mathrm{eval}}_{h,i}\widehat c_i.
  \label{eq:communication-overhead-per-evaluation}
\end{equation}
For the two instances with $\mathcal H_i^+=\varnothing$, we drew
$\widehat c_i$ from a normal distribution with the mean and sample
standard deviation of the available estimates for the same $(I,T)$
and set negative draws to zero.
The client timer stopped on return, potentially before all samples
arrived.  This may underestimate waiting time.  The median overhead
was $0.095\,\mathrm{s}$ per call with interquartile range
$[0.023,0.171]\,\mathrm{s}$.  Estimates ranged from $0.00073$ to
$27.49\,\mathrm{s}$ and increased with logical size (Spearman
correlation $0.903$).  The two largest values ($27.49$ and $21.61\,\mathrm{s}$)
contributed to a mean of $0.389\,\mathrm{s}$.  Differences in
\cref{tab:communication-overhead} reflect remote call counts.
For fixed penalties, the single-call estimate is $\widehat c_i$.

\begin{table}[!htbp]
  \centering
  \caption{Estimated communication overhead per run over 185 instances.}
  \label{tab:communication-overhead}
  \small
  \begin{tabular}{@{}lrr@{}}
    \toprule
    Method & Median [s] & $[Q_1,Q_3]$ [s] \\
    \midrule
    Fixed multiobjective              & 0.476 & $[0.116,0.855]$ \\
    Iterative biobjective + repair    & 1.041 & $[0.315,2.356]$ \\
    Iterative multiobjective + repair & 2.886 & $[0.607,5.301]$ \\
    Nelder--Mead                       & 4.221 & $[1.062,7.758]$ \\
    Nelder--Mead + repair              & 4.351 & $[1.170,8.108]$ \\
    Randomized Nelder--Mead + repair  & 0     & $[0,0]$ \\
    \bottomrule
  \end{tabular}
\end{table}

\FloatBarrier
\subsection{Reference Accuracy and Extrapolation}
\label{app:reference-accuracy}

We study the iterative biobjective method (\cref{sec:method-iterative-bicriteria}).
On the QPU, we start at $\eta=1$ with the peak-demand estimate as
$v_B^{\mathrm{ref}}$, which consistency repair can lower.
\Cref{alg:sampled-phase} caps the ordinary breakpoint at $100\eta$ on
acceptance and doubles $\eta$ on rejection.  We use extrapolation
only with exact solves.

\paragraph{Peak-demand estimate.}
All 185 instances admit a feasible schedule on the grid
(\cref{sec:study-instances}).  Its cost bounds $g(0)$ from above.
Each unit satisfies $maxgen_i\,varcost_i\leq 675<1{,}000\leq startcost_i$.
The repeated peak dispatch has the same integral total in every
period.  Since demand varies and is integral, this dispatch incurs
at least one unit of squared error.  With $\lambda_a$ from
\cref{sec:study-methods}, we obtain
\[
  g(0)\leq T\sum_i\bigl(startcost_i+maxgen_i\,varcost_i\bigr)
     <\lambda_a\leq v_B^{\mathrm{ref}}.
\]

\newpage
\paragraph{Exact searches on two-unit instances.}
To study the effect of reference accuracy (\cref{cor:critical-penalty}),
we used the 40 profiles $g$ from \cref{sec:empirical-calibration}.
Each search starts at $\eta_0=1$ and holds $v_B^{\mathrm{ref}}$ fixed
at $g(0)$, the peak-demand estimate, or the all-off cost
$\lambda_a\sum_t rd_t^2$.

For a minimizing level $v>0$ of $g(v)+\eta_k v$, the \emph{ordinary update}
of \cref{prop:one-direction-dichotomic-search} moves to the breakpoint
$\widehat\eta_{k+1}=(v_B^{\mathrm{ref}}-g(v))/v$.
The \emph{extrapolated update} of \cref{prop:inexact-search} with
$a=c=0$ takes twice this step, $\eta_{k+1}=2\widehat\eta_{k+1}-\eta_k$.
If $\widehat\eta_{k+1}=\eta_k$, both rules move to
$\lfloor\eta_k\rfloor+1$ to break the tie.  We followed every minimizing
level at ties.  For the extrapolated update, the contraction in the
proof of \cref{prop:inexact-search} gives an upper bound of
$2+\lfloor\log_2(d_0/\delta)\rfloor$ calls for $d_0>0$, where we
take the largest initial primary gap among all minimizing solutions.
All 240 searches respected their call bounds
(\cref{tab:exact-replays}).  The counts exclude the cost of obtaining
the reference.

\begin{table}[!htbp]
  \centering
  \caption{Medians over 40 two-unit instances.  Min and Max give the
  fewest and most calls over all tie choices.  Ratio is the stopping
  weight divided by $\eta_{\mathrm{crit}}(0)$ for each instance.
  If a final integer step breaks a tie, we count the extra call and
  use the weight just before it for the ratio.}
  \label{tab:exact-replays}
  \small
  \begin{tabular*}{\linewidth}{@{\extracolsep{\fill}}lrrrrrr@{}}
    \toprule
    & \multicolumn{3}{c}{Ordinary update}
    & \multicolumn{3}{c@{}}{Extrapolated update}\\
    \cmidrule(lr){2-4}\cmidrule(l){5-7}
    Reference & Min calls & Max calls & Ratio & Min calls & Max calls & Ratio\\
    \midrule
    Tight $g(0)$ & 3 & 4 & 1.00 & 2 & 2 & 1.67\\
    Peak-demand estimate & 2 & 2 & 1,527.77 & 2 & 2 & 3,055.53\\
    All units off & 2 & 2 & 46,724.63 & 2 & 2 & 93,449.26\\
    \bottomrule
  \end{tabular*}
\end{table}

With $g(0)$, the ordinary update always reached the critical weight
(ratio $1$), where a technically infeasible state can still tie.
Extrapolation exceeded the threshold by $67\%$ at the median (ratio
$1.67$).  Even with ties favoring the ordinary update, extrapolation
saved calls on 23 instances and tied on 17.  With either loose
reference, both searches stopped after two calls.  The median
ratios of stopping weight to critical weight exceeded $1{,}000$
for both updates and both loose references.

On 38 instances the QPU used more calls than the longest ordinary
search with $g(0)$.  Differences in the reference and update rule
prevent us from isolating the effect of sampling error.

\newgeometry{margin=15mm}
\begin{landscape}
\subsection{Detailed Results by Instance Size}
\label{app:instance-size-medians}
\begingroup
\scriptsize
\setlength{\tabcolsep}{1.5pt}
\renewcommand{\arraystretch}{0.97}
\setlength{\LTcapwidth}{\linewidth}
\setlength{\LTleft}{\fill}
\setlength{\LTright}{\fill}
\begin{longtable}{@{}rr*{7}{rrrrrr}@{}}
\caption{Medians over all five versions of each size in the \emph{Overall best--repaired} scope,
including infeasible selections. $I$ and $T$ count units and periods.
$V_D=V_{\mathrm{dem}}$ and $V_T=V_{\mathrm{tech}}$ are unweighted violation scores.
The gap column $G$ gives $100G_{h,i}$ from \eqref{eq:objective-deviation} in percent.
$N$ counts evaluations. $T_{\Sigma}$ and $T_Q$ give CPU+QPU and QPU time in seconds.
For fixed penalties (one 100-read call), $n_F$ counts fully feasible versions
and $T_{\Sigma}$ is an estimate.}
\label{tab:appendix-instance-medians}\\
\toprule
\multirow{2}{*}{$I$} & \multirow{2}{*}{$T$} & \multicolumn{6}{c}{Fixed multiobjective} & \multicolumn{6}{c}{\shortstack{Iterative biobjective\\+ repair}} & \multicolumn{6}{c}{\shortstack{Iterative multiobjective\\+ repair}} & \multicolumn{6}{c}{Nelder--Mead} & \multicolumn{6}{c}{\shortstack{Nelder--Mead\\+ repair}} & \multicolumn{6}{c}{\shortstack{Randomized Nelder--Mead\\+ repair}} & \multicolumn{6}{c}{Fixed penalties} \\
\cmidrule(lr){3-8} \cmidrule(lr){9-14} \cmidrule(lr){15-20} \cmidrule(lr){21-26} \cmidrule(lr){27-32} \cmidrule(lr){33-38} \cmidrule(lr){39-44}
 & & $V_D$ & $V_T$ & $G$ & $N$ & $T_{\Sigma}$ & $T_Q$ & $V_D$ & $V_T$ & $G$ & $N$ & $T_{\Sigma}$ & $T_Q$ & $V_D$ & $V_T$ & $G$ & $N$ & $T_{\Sigma}$ & $T_Q$ & $V_D$ & $V_T$ & $G$ & $N$ & $T_{\Sigma}$ & $T_Q$ & $V_D$ & $V_T$ & $G$ & $N$ & $T_{\Sigma}$ & $T_Q$ & $V_D$ & $V_T$ & $G$ & $N$ & $T_{\Sigma}$ & $T_Q$ & $V_D$ & $V_T$ & $G$ & $n_F$ & $T_{\Sigma}$ & $T_Q$ \\
\midrule
\endfirsthead
\multicolumn{44}{c}{\tablename~\thetable\ (continued)}\\
\toprule
\multirow{2}{*}{$I$} & \multirow{2}{*}{$T$} & \multicolumn{6}{c}{Fixed multiobjective} & \multicolumn{6}{c}{\shortstack{Iterative biobjective\\+ repair}} & \multicolumn{6}{c}{\shortstack{Iterative multiobjective\\+ repair}} & \multicolumn{6}{c}{Nelder--Mead} & \multicolumn{6}{c}{\shortstack{Nelder--Mead\\+ repair}} & \multicolumn{6}{c}{\shortstack{Randomized Nelder--Mead\\+ repair}} & \multicolumn{6}{c}{Fixed penalties} \\
\cmidrule(lr){3-8} \cmidrule(lr){9-14} \cmidrule(lr){15-20} \cmidrule(lr){21-26} \cmidrule(lr){27-32} \cmidrule(lr){33-38} \cmidrule(lr){39-44}
 & & $V_D$ & $V_T$ & $G$ & $N$ & $T_{\Sigma}$ & $T_Q$ & $V_D$ & $V_T$ & $G$ & $N$ & $T_{\Sigma}$ & $T_Q$ & $V_D$ & $V_T$ & $G$ & $N$ & $T_{\Sigma}$ & $T_Q$ & $V_D$ & $V_T$ & $G$ & $N$ & $T_{\Sigma}$ & $T_Q$ & $V_D$ & $V_T$ & $G$ & $N$ & $T_{\Sigma}$ & $T_Q$ & $V_D$ & $V_T$ & $G$ & $N$ & $T_{\Sigma}$ & $T_Q$ & $V_D$ & $V_T$ & $G$ & $n_F$ & $T_{\Sigma}$ & $T_Q$ \\
\midrule
\endhead
\midrule
\multicolumn{44}{r}{Continued on next page}\\
\endfoot
\bottomrule
\endlastfoot
2 & 3 & 0 & 0 & 0.00 & 5 & 0.70 & 0.62 & 0 & 0 & 0.00 & 12 & 0.45 & 0.30 & 0 & 0 & 0.00 & 11 & 0.40 & 0.28 & 0 & 0 & 0.00 & 33 & 0.94 & 0.90 & 0 & 0 & 0.00 & 55 & 1.84 & 1.37 & 0 & 0 & 0.00 & 32 & 0.47 & 0.00 & 0 & 0 & 0.00 & 5 & 0.027 & 0.026 \\
2 & 6 & 0 & 0 & 0.09 & 5 & 0.76 & 0.67 & 0 & 0 & 0.68 & 10 & 0.44 & 0.27 & 0 & 0 & 0.00 & 23 & 1.04 & 0.62 & 0 & 0 & 0.00 & 46 & 1.27 & 1.18 & 0 & 0 & 0.00 & 52 & 1.95 & 1.33 & 0 & 0 & 0.00 & 42 & 1.17 & 0.00 & 0 & 0 & 0.09 & 5 & 0.029 & 0.027 \\
2 & 9 & 0 & 0 & 0.64 & 5 & 0.74 & 0.65 & 0 & 0 & 1.61 & 12 & 0.95 & 0.31 & 0 & 0 & 0.32 & 24 & 1.44 & 0.63 & 0 & 0 & 0.64 & 35 & 1.05 & 0.93 & 0 & 0 & 0.00 & 56 & 2.81 & 1.56 & 0 & 0 & 0.96 & 34 & 1.49 & 0.00 & 0 & 0 & 1.28 & 5 & 0.030 & 0.026 \\
2 & 12 & 0 & 0 & 1.53 & 5 & 0.77 & 0.66 & 0 & 0 & 1.53 & 12 & 1.02 & 0.31 & 0 & 0 & 1.22 & 23 & 1.67 & 0.59 & 0 & 0 & 1.22 & 43 & 1.28 & 1.11 & 0 & 0 & 0.14 & 51 & 3.01 & 1.35 & 0 & 0 & 2.14 & 55 & 2.59 & 0.00 & 0 & 0 & 2.14 & 5 & 0.032 & 0.027 \\
2 & 15 & 0 & 0 & 2.62 & 5 & 0.73 & 0.60 & 0 & 0 & 1.74 & 17 & 1.03 & 0.43 & 0 & 0 & 2.04 & 26 & 1.84 & 0.69 & 0 & 0 & 1.45 & 40 & 1.21 & 1.05 & 0 & 0 & 0.87 & 55 & 3.08 & 1.45 & 0 & 0 & 3.49 & 46 & 4.32 & 0.00 & 0 & 0 & 2.91 & 5 & 0.031 & 0.025 \\
2 & 18 & 0 & 0 & 3.07 & 5 & 0.89 & 0.77 & 0 & 0 & 3.62 & 12 & 0.82 & 0.36 & 0 & 0 & 2.51 & 27 & 2.23 & 0.78 & 0 & 0 & 2.79 & 42 & 1.46 & 1.22 & 0 & 0 & 2.51 & 38 & 2.47 & 1.08 & 0 & 0 & 4.18 & 32 & 4.13 & 0.00 & 0 & 0 & 2.79 & 5 & 0.034 & 0.029 \\
2 & 21 & 0 & 0 & 3.73 & 5 & 0.86 & 0.73 & 0 & 0 & 3.46 & 10 & 0.93 & 0.31 & 0 & 0 & 3.20 & 27 & 2.35 & 0.76 & 0 & 0 & 2.66 & 43 & 1.38 & 1.16 & 0 & 0 & 3.46 & 62 & 3.86 & 1.73 & 0 & 0 & 4.80 & 32 & 4.44 & 0.00 & 0 & 0 & 4.26 & 5 & 0.035 & 0.028 \\
2 & 24 & 0 & 0 & 5.12 & 5 & 1.00 & 0.86 & 0 & 0 & 4.35 & 10 & 0.87 & 0.31 & 0 & 0 & 3.84 & 27 & 2.69 & 0.81 & 0 & 0 & 3.58 & 42 & 1.50 & 1.27 & 0 & 0 & 3.33 & 60 & 4.25 & 1.84 & 0 & 0 & 5.38 & 33 & 4.13 & 0.00 & 0 & 0 & 4.86 & 5 & 0.039 & 0.031 \\
\addlinespace[3pt]
4 & 3 & 0 & 0 & 26.54 & 5 & 0.79 & 0.63 & 0 & 0 & 30.94 & 16 & 0.74 & 0.41 & 0 & 0 & 18.05 & 14 & 0.69 & 0.38 & 0 & 0 & 0.00 & 39 & 1.12 & 1.01 & 0 & 0 & 0.00 & 52 & 2.02 & 1.34 & 0 & 0 & 0.03 & 49 & 1.11 & 0.00 & 0 & 0 & 0.12 & 5 & 0.029 & 0.026 \\
4 & 6 & 0 & 0 & 26.15 & 5 & 0.82 & 0.69 & 0 & 0 & 25.99 & 13 & 0.73 & 0.36 & 0 & 0 & 25.73 & 28 & 1.90 & 0.76 & 0 & 0 & 25.57 & 42 & 1.32 & 1.16 & 0 & 0 & 0.43 & 54 & 2.85 & 1.49 & 0 & 0 & 23.63 & 50 & 1.92 & 0.00 & 0 & 0 & 26.31 & 5 & 0.033 & 0.027 \\
4 & 9 & 0 & 0 & 22.70 & 5 & 1.00 & 0.84 & 0 & 0 & 22.97 & 13 & 0.92 & 0.37 & 0 & 0 & 22.40 & 28 & 2.40 & 0.82 & 0 & 0 & 22.40 & 44 & 1.58 & 1.33 & 0 & 0 & 21.97 & 50 & 3.33 & 1.52 & 0 & 0 & 23.11 & 36 & 2.13 & 0.00 & 0 & 0 & 23.41 & 5 & 0.039 & 0.030 \\
4 & 12 & 0 & 0 & 20.74 & 5 & 0.95 & 0.76 & 0 & 0 & 21.03 & 10 & 1.07 & 0.27 & 0 & 0 & 20.50 & 27 & 2.83 & 0.82 & 0 & 0 & 19.85 & 55 & 2.05 & 1.66 & 0 & 0 & 19.99 & 56 & 4.37 & 1.60 & 0 & 0 & 21.70 & 32 & 3.16 & 0.00 & 0 & 0 & 20.65 & 5 & 0.041 & 0.029 \\
4 & 15 & 0 & 0 & 19.48 & 5 & 1.04 & 0.84 & 0 & 0 & 19.02 & 10 & 1.23 & 0.28 & 0 & 0 & 18.52 & 29 & 3.41 & 0.81 & 0 & 0 & 18.75 & 45 & 1.66 & 1.26 & 0 & 0 & 18.52 & 30 & 2.79 & 0.85 & 0 & 0 & 19.64 & 28 & 3.70 & 0.00 & 0 & 0 & 19.46 & 5 & 0.043 & 0.030 \\
4 & 18 & 0 & 0 & 20.78 & 5 & 1.12 & 0.82 & 0 & 0 & 17.59 & 10 & 1.10 & 0.29 & 0 & 0 & 17.04 & 29 & 4.02 & 0.87 & 0 & 0 & 17.39 & 46 & 1.80 & 1.34 & 0 & 0 & 17.51 & 51 & 5.04 & 1.50 & 0 & 0 & 18.25 & 27 & 3.76 & 0.00 & 0 & 0 & 25.28 & 5 & 0.045 & 0.030 \\
4 & 21 & 0 & 0 & 21.98 & 5 & 1.15 & 0.81 & 0 & 0 & 17.30 & 10 & 1.20 & 0.29 & 0 & 0 & 19.13 & 29 & 4.61 & 0.90 & 0 & 0 & 17.73 & 53 & 2.24 & 1.57 & 0 & 0 & 16.29 & 40 & 4.72 & 1.14 & 0 & 0 & 17.33 & 30 & 5.65 & 0.00 & 0 & 0 & 31.36 & 4 & 0.049 & 0.030 \\
4 & 24 & 0 & 0 & 32.10 & 5 & 1.19 & 0.88 & 0 & 0 & 16.25 & 10 & 1.74 & 0.31 & 0 & 0 & 17.20 & 29 & 5.37 & 0.90 & 0 & 0 & 17.18 & 33 & 1.48 & 1.02 & 0 & 0 & 20.12 & 45 & 6.10 & 1.39 & 0 & 0 & 16.40 & 32 & 5.65 & 0.00 & 0 & 0 & 32.41 & 5 & 0.054 & 0.031 \\
\addlinespace[3pt]
6 & 3 & 0 & 0 & 56.34 & 5 & 0.85 & 0.75 & 0 & 0 & 62.08 & 13 & 0.75 & 0.37 & 0 & 0 & 29.41 & 19 & 1.26 & 0.55 & 0 & 0 & 0.03 & 45 & 1.35 & 1.19 & 0 & 0 & 0.05 & 56 & 2.48 & 1.46 & 0 & 0 & 14.21 & 41 & 1.08 & 0.00 & 0 & 0 & 14.09 & 5 & 0.034 & 0.028 \\
6 & 6 & 0 & 0 & 49.72 & 5 & 0.90 & 0.73 & 0 & 0 & 50.69 & 12 & 1.25 & 0.34 & 0 & 0 & 35.67 & 27 & 2.39 & 0.78 & 0 & 0 & 13.90 & 52 & 1.72 & 1.39 & 0 & 0 & 13.99 & 52 & 3.74 & 1.51 & 0 & 0 & 51.45 & 62 & 3.71 & 0.00 & 0 & 0 & 50.64 & 5 & 0.038 & 0.028 \\
6 & 9 & 0 & 0 & 45.64 & 5 & 1.15 & 0.87 & 0 & 0 & 45.48 & 11 & 1.28 & 0.34 & 0 & 0 & 45.10 & 30 & 3.35 & 0.89 & 0 & 0 & 45.41 & 50 & 1.85 & 1.46 & 0 & 0 & 44.99 & 46 & 4.07 & 1.40 & 0 & 0 & 45.63 & 32 & 2.58 & 0.00 & 0 & 0 & 45.76 & 5 & 0.046 & 0.031 \\
6 & 12 & 0 & 0 & 42.96 & 5 & 1.16 & 0.84 & 0 & 0 & 50.52 & 10 & 1.76 & 0.30 & 0 & 0 & 40.83 & 30 & 3.97 & 0.90 & 0 & 0 & 43.79 & 32 & 1.50 & 0.99 & 0 & 0 & 40.89 & 54 & 5.00 & 1.58 & 0 & 0 & 41.92 & 32 & 3.72 & 0.00 & 0 & 0 & 48.93 & 5 & 0.050 & 0.030 \\
6 & 15 & 0 & 0 & 45.91 & 5 & 1.25 & 0.89 & 0 & 0 & 44.75 & 10 & 1.96 & 0.31 & 0 & 0 & 38.33 & 31 & 5.32 & 0.97 & 0 & 0 & 38.29 & 54 & 2.34 & 1.68 & 0 & 0 & 37.99 & 44 & 5.35 & 1.37 & 0 & 0 & 38.36 & 32 & 4.71 & 0.00 & 0 & 0 & 48.64 & 3 & 0.056 & 0.031 \\
6 & 18 & 0 & 0 & 64.54 & 5 & 1.32 & 0.89 & 0 & 0 & 40.41 & 12 & 2.51 & 0.37 & 0 & 0 & 40.45 & 29 & 5.61 & 0.90 & 0 & 0 & 40.70 & 49 & 2.22 & 1.53 & 0 & 0 & 37.35 & 56 & 8.28 & 1.73 & 0 & 0 & 35.93 & 28 & 4.76 & 0.00 & 0 & 1 & 62.42 & 1 & 0.063 & 0.031 \\
6 & 21 & 0 & 1 & 57.56 & 5 & 1.43 & 0.89 & 0 & 0 & 36.07 & 10 & 2.70 & 0.31 & 0 & 0 & 54.78 & 32 & 7.18 & 1.00 & 0 & 0 & 44.08 & 49 & 2.35 & 1.52 & 0 & 0 & 33.96 & 49 & 8.04 & 1.53 & 0 & 0 & 33.50 & 32 & 7.51 & 0.00 & 0 & 1 & 57.10 & 2 & 0.065 & 0.031 \\
6 & 24 & 0 & 2 & 72.65 & 5 & 1.47 & 0.89 & 0 & 0 & 32.19 & 13 & 3.31 & 0.40 & 0 & 0 & 56.97 & 32 & 8.59 & 1.00 & 0 & 0 & 48.86 & 41 & 2.15 & 1.28 & 0 & 0 & 32.35 & 46 & 7.59 & 1.43 & 0 & 0 & 31.38 & 29 & 6.95 & 0.00 & 0 & 1 & 80.79 & 2 & 0.071 & 0.031 \\
\addlinespace[3pt]
8 & 3 & 0 & 0 & 66.55 & 5 & 0.81 & 0.65 & 0 & 0 & 69.36 & 13 & 1.03 & 0.37 & 0 & 0 & 54.64 & 29 & 1.86 & 0.76 & 0 & 0 & 14.34 & 55 & 1.70 & 1.45 & 0 & 0 & 8.39 & 41 & 2.40 & 1.19 & 0 & 0 & 20.07 & 53 & 1.92 & 0.00 & 0 & 0 & 48.34 & 5 & 0.035 & 0.026 \\
8 & 6 & 0 & 0 & 60.56 & 5 & 1.09 & 0.77 & 0 & 0 & 60.51 & 10 & 1.59 & 0.29 & 0 & 0 & 41.40 & 30 & 3.18 & 0.91 & 0 & 0 & 54.72 & 48 & 1.94 & 1.45 & 0 & 0 & 42.91 & 45 & 3.65 & 1.37 & 0 & 0 & 61.03 & 55 & 4.17 & 0.00 & 0 & 0 & 61.01 & 5 & 0.045 & 0.029 \\
8 & 9 & 0 & 0 & 54.46 & 5 & 1.28 & 0.88 & 0 & 0 & 54.05 & 10 & 1.71 & 0.31 & 0 & 0 & 53.95 & 30 & 4.59 & 0.93 & 0 & 0 & 54.13 & 48 & 2.07 & 1.50 & 0 & 0 & 54.14 & 52 & 6.16 & 1.61 & 0 & 0 & 54.53 & 29 & 3.53 & 0.00 & 0 & 0 & 63.09 & 3 & 0.054 & 0.031 \\
8 & 12 & 0 & 0 & 76.05 & 5 & 1.34 & 0.88 & 0 & 0 & 50.23 & 12 & 2.47 & 0.37 & 0 & 0 & 49.15 & 32 & 5.57 & 1.00 & 0 & 0 & 49.04 & 43 & 2.19 & 1.33 & 0 & 0 & 49.06 & 45 & 6.06 & 1.39 & 0 & 0 & 49.31 & 32 & 5.30 & 0.00 & 0 & 1 & 73.50 & 1 & 0.073 & 0.031 \\
8 & 15 & 0 & 0 & 59.17 & 5 & 1.48 & 0.89 & 0 & 0 & 45.19 & 18 & 3.97 & 0.56 & 0 & 0 & 60.67 & 35 & 8.37 & 1.09 & 0 & 0 & 57.11 & 46 & 2.47 & 1.44 & 0 & 0 & 57.22 & 51 & 8.82 & 1.59 & 0 & 0 & 44.19 & 33 & 7.02 & 0.00 & 0 & 2 & 90.73 & 0 & 0.071 & 0.031 \\
8 & 18 & 0 & 3 & 84.09 & 5 & 0.95 & 0.16 & 0 & 0 & 52.45 & 20 & 2.89 & 0.62 & 0 & 0 & 113.08 & 38 & 8.96 & 1.18 & 0 & 1 & 54.40 & 55 & 3.18 & 1.72 & 0 & 0 & 52.43 & 58 & 11.18 & 1.81 & 0 & 0 & 40.43 & 28 & 7.21 & 0.00 & 0 & 3 & 101.45 & 0 & 0.078 & 0.031 \\
\addlinespace[3pt]
10 & 3 & 0 & 0 & 96.00 & 5 & 0.34 & 0.14 & 0 & 0 & 89.72 & 20 & 1.09 & 0.54 & 0 & 0 & 84.87 & 29 & 2.32 & 0.82 & 0 & 0 & 18.00 & 53 & 1.81 & 1.46 & 0 & 0 & 12.32 & 48 & 3.20 & 1.41 & 0 & 0 & 54.77 & 56 & 3.02 & 0.00 & 0 & 0 & 87.88 & 5 & 0.044 & 0.028 \\
10 & 6 & 0 & 0 & 90.39 & 5 & 0.52 & 0.16 & 0 & 0 & 87.04 & 12 & 1.15 & 0.37 & 0 & 0 & 86.87 & 32 & 4.05 & 1.00 & 0 & 0 & 87.06 & 38 & 1.93 & 1.18 & 0 & 0 & 86.79 & 44 & 4.40 & 1.37 & 0 & 0 & 87.38 & 32 & 3.20 & 0.00 & 0 & 0 & 87.06 & 5 & 0.061 & 0.031 \\
10 & 9 & 0 & 0 & 94.21 & 5 & 0.67 & 0.16 & 0 & 0 & 79.70 & 15 & 1.74 & 0.46 & 0 & 0 & 79.74 & 33 & 5.78 & 1.01 & 0 & 0 & 80.06 & 53 & 3.19 & 1.65 & 0 & 0 & 79.44 & 46 & 6.82 & 1.43 & 0 & 0 & 80.02 & 28 & 10.65 & 0.00 & 0 & 1 & 95.07 & 2 & 0.088 & 0.031 \\
10 & 12 & 0 & 1 & 95.04 & 5 & 0.87 & 0.16 & 0 & 0 & 73.58 & 18 & 3.09 & 0.56 & 0 & 0 & 105.00 & 39 & 8.53 & 1.22 & 0 & 0 & 91.33 & 42 & 2.65 & 1.31 & 0 & 0 & 74.98 & 33 & 5.97 & 1.03 & 0 & 0 & 73.56 & 37 & 26.41 & 0.00 & 0 & 3 & 125.57 & 1 & 0.099 & 0.031 \\
\addlinespace[3pt]
12 & 3 & 0 & 0 & 82.11 & 5 & 0.38 & 0.15 & 0 & 0 & 91.87 & 20 & 1.32 & 0.58 & 0 & 0 & 66.77 & 31 & 2.95 & 0.93 & 0 & 0 & 36.86 & 50 & 2.03 & 1.55 & 0 & 0 & 20.40 & 56 & 4.01 & 1.64 & 0 & 0 & 52.32 & 49 & 5.53 & 0.00 & 0 & 0 & 73.05 & 5 & 0.048 & 0.030 \\
12 & 6 & 0 & 1 & 115.70 & 5 & 0.67 & 0.15 & 0 & 0 & 106.11 & 15 & 1.95 & 0.47 & 0 & 0 & 101.83 & 33 & 4.93 & 1.02 & 0 & 0 & 80.47 & 58 & 2.68 & 1.79 & 0 & 0 & 104.58 & 48 & 5.80 & 1.49 & 0 & 0 & 106.78 & 50 & 9.93 & 0.00 & 0 & 0 & 113.65 & 3 & 0.067 & 0.031 \\
12 & 9 & 0 & 1 & 101.30 & 5 & 0.87 & 0.16 & 0 & 0 & 97.98 & 17 & 3.00 & 0.53 & 0 & 0 & 98.33 & 37 & 7.72 & 1.16 & 0 & 0 & 98.01 & 45 & 2.50 & 1.41 & 0 & 0 & 97.90 & 50 & 8.48 & 1.56 & 0 & 0 & 98.32 & 27 & 7.52 & 0.00 & 0 & 1 & 120.53 & 1 & 0.083 & 0.031 \\
\end{longtable}
\endgroup
\end{landscape}
\restoregeometry

\newgeometry{margin=15mm}
\begin{figure}[p]
  \centering
  \includegraphics[width=\linewidth]{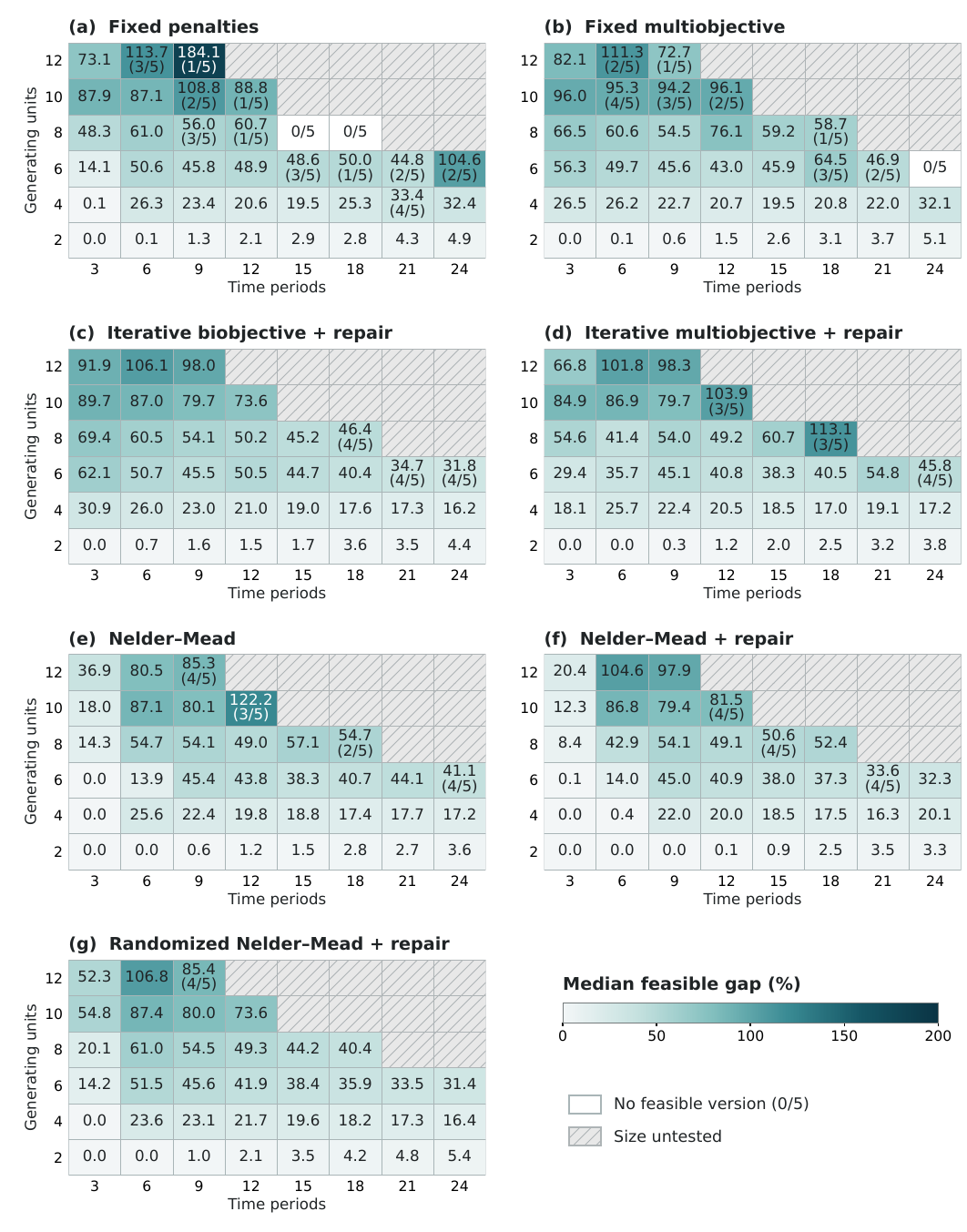}
  \caption{Median objective gap (\%) to the Gurobi MILP reference for all
  seven methods and 37 tested sizes in the \emph{Overall best--repaired}
  scope.  All panels share a color scale.  Each cell uses only fully feasible
  versions and gives their count in parentheses when fewer than five
  contribute.  A white cell marked $0/5$ indicates that no version was
  feasible.  Hatched cells denote untested sizes.
  The medians in Table~\ref{tab:appendix-instance-medians} use all five
  versions, including those with infeasible schedules.}
  \label{fig:method-size-heatmaps}
\end{figure}
\restoregeometry

\begin{figure}[p]
  \centering
  \includegraphics[width=\linewidth]{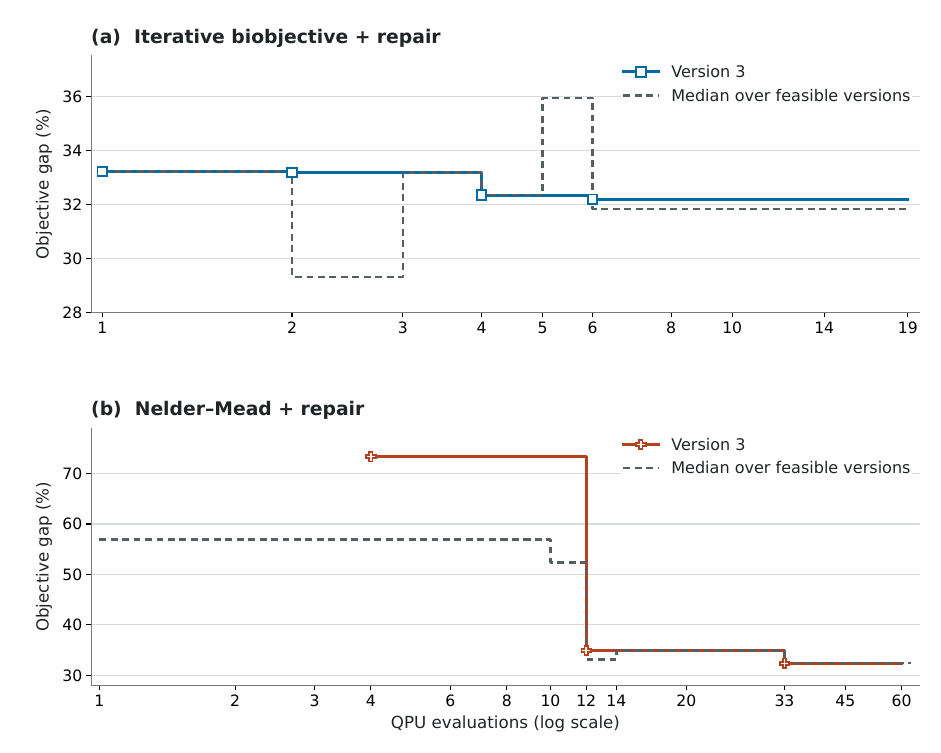}
  \caption{Objective gap for version 3 of the six-unit, 24-period family
  and the median over its currently feasible versions (dashed line,
  \cref{fig:method-progress}, lower right).  Markers show the first feasible
  schedule for version 3 and subsequent cost reductions.  In (a), the
  median rises at call five when another version becomes feasible.  In
  (b), version 3 determines the median from call 14 onward.  Its improvement
  at call 33 lowers the median by $2.56$ percentage points at unchanged
  coverage.  The panels use different axis scales.}
  \label{fig:method-instance-progress}
\end{figure}

\end{document}